\documentclass[aps,twocolumn,superscriptaddress,floatfix,longbibliography]{revtex4-2}

\usepackage[utf8]{inputenc}
\usepackage[T1]{fontenc}
\usepackage{lmodern}
\usepackage{newtxtext}

\usepackage{amsmath}
\usepackage{amssymb}
\usepackage{amsthm}
\usepackage{amscd}
\usepackage{mathtools}
\usepackage{empheq}
\usepackage{mathrsfs}
\usepackage{dsfont}
\usepackage{scalerel}

\usepackage{graphicx}
\usepackage{grffile}
\usepackage{xcolor}
\usepackage{subcaption}
\usepackage{sidecap}

\usepackage{tikz}
\usetikzlibrary{arrows.meta, positioning, shapes.geometric, decorations.pathmorphing}

\usepackage{etoolbox}
\usepackage[mathlines]{lineno}
\usepackage[ruled]{algorithm2e}

\usepackage[colorlinks=true, pdfstartview=FitV, linkcolor=blue, citecolor=blue, urlcolor=blue]{hyperref}

\makeatletter
\renewcommand{\p@subsubsection}{\thesection\,}

\renewcommand{\subsubsection}{\@startsection{subsubsection}{3}{\z@}%
  {2ex \@plus 1ex \@minus .1ex}%
  {1ex \@plus .1ex}%
  {\normalfont\small\bfseries}}
\makeatother

\makeatletter
\def\appendix@toc@setup{%
  \let\oldl@section\l@section
  \def\l@section##1##2{%
    \begingroup
    \def\numberline####1{\makebox[6.5em][l]{Appendix ####1.\quad}}%
    \oldl@section{##1}{##2}%
    \endgroup
  }%
}
\apptocmd{\appendix}{\addtocontents{toc}{\protect\appendix@toc@setup}}{}{}
\makeatother

\usepackage{amscd}
\usepackage{amsmath}
\usepackage{amssymb}
\usepackage{graphicx}%
\usepackage{xcolor} 
\definecolor{rred}{rgb}{0.7,0,0.1}
\definecolor{greenrb}{rgb}{0.2,0.6,0.2}
\definecolor{ccyan}{rgb}{0,.5,1}
\definecolor{revisionpurple}{RGB}{128,0,128}
\definecolor{ppink}{rgb}{1,0.1,0.6}

\usepackage[ruled]{algorithm2e}
\usepackage{needspace}
\usepackage{newtxtext}
\usepackage{booktabs}
\usepackage{bm}

\usepackage[colorlinks=true, pdfstartview=FitV, linkcolor=blue,
            citecolor=blue, urlcolor=blue]{hyperref} 
            
\usepackage{subcaption}            
\usepackage{sidecap}
\usepackage{grffile}

\graphicspath{{./Prelim_results/}}

\def\bea{\begin{equation} \begin{aligned}}
\def\eea{\end{aligned} \end{equation}}
\def\beas{\begin{equation*} \begin{aligned}}
\def\eeas{\end{aligned} \end{equation*}}
\def\bes{\begin{equation*}}
\def\ees{\end{equation*}}

\def\be{\begin{equation}}
\def\ee{\end{equation}}
\def\adots{
  \mathinner{\mkern1mu\raise1pt\hbox{.}\mkern2mu\raise4pt\hbox{.}
  \mkern2mu\raise7pt\vbox{\kern7pt\hbox{.}}\mkern1mu}}

\newtheorem{rem}{Remark}[section]
\newtheorem{thm}{Theorem}
\def\br{\begin{rem}}
\def\er{\end{rem}}
\def\bi{\begin{itemize}}
\def\ei{\end{itemize}}
\def\ben{\begin{enumerate}}
\def\een{\end{enumerate}}

\begin{document}
\bibliographystyle{ieeetr}
\title{When Memory Matters in Mode Reduction:\\ Data-Free Prediction of Isochrons and Noise-Driven Chaos in Delay Equations}
\author{Micka{\"e}l D. Chekroun}
\affiliation{Department of Atmospheric \& Oceanic Sciences, University of California, Los Angeles, CA 90095-1565, USA}
\affiliation{Department of Earth and Planetary Sciences, Weizmann Institute of Science, Rehovot 76100, Israel}
\email{mchekroun@atmos.ucla.edu}
\author{Honghu Liu}
\affiliation{Department of Mathematics, Virginia Tech, Blacksburg, VA 24061, USA}
\date{\today}

\begin{abstract}
A nonlinear oscillation that depends on its own past keeps a record of every perturbation it receives, and it is through this record that random kicks may turn a regular rhythm into chaos. Whether such a response, which unfolds in the infinite-dimensional space of histories and carries the dynamics from a limit cycle to shear-induced chaos, can be predicted from the dynamics of the critical mode alone is the question addressed here for delay equations. We show that it can, provided that the interactions slaved to this mode are given the right amount of memory. To this end, we derive Backward--Forward (BF) normal forms for delay equations, in which the infinite memory implicit to a center manifold is replaced by finite horizons, and we show that these horizons need not be learned from solutions, as they are determined by the equation itself through an attractor matching principle, which requires that a normal form of low order match the limit cycle predicted by a center-manifold normal form of higher order. 

This principle is given the form of a theorem, which guarantees that matching horizons exist and specifies how the memory must vary with the amplitude of the oscillation, so that the accuracy of higher order is carried by a few memory horizons rather than by additional monomials. Applied to a delay model of cloud--rain oscillations, where the memory is that which the cloud keeps of its own rain, the resulting planar equation reconstructs with remarkable fidelity the isochrons of the delay equation, namely the hidden geometry that decides how each perturbation advances or delays the oscillation. Although the horizons are determined from the limit cycle alone, the isochrons are recovered around a strongly asymmetric cycle, from the vicinity of the steady state to beyond the cycle itself, where the classical Stuart--Landau equation misplaces them. Because this geometry is right, the planar equation predicts the nonlinear response to intermittent rain and turbulent fluctuations, even when these displace the oscillation far from its natural rhythm, and it does so without data, since no solution of the delay equation, forced or not, enters its derivation. The onset of noise-driven chaos, the broadband spectrum of the response, and the stretching and folding of its snapshot attractors are thereby traced back to the interplay between a single pair of modes, the rain that these modes trigger, and the kicks they receive. Finite memory emerges in this light as an organizing principle for the data-free reduction of delay systems subject to noise.
\end{abstract}
\maketitle

\begin{quotation}
\noindent{\bf Many rhythms in nature arise because a system responds to its own past: a cloud is thinned by the rain it formed minutes earlier, and the tropical Pacific responds to winds that blew months before. When such rhythms are jolted at random, they may lose their regularity and become chaotic, and predicting when and how this happens requires either simulating the full system or learning from its data. We show that a single oscillating mode suffices, provided that the processes it entrains are allowed to remember for the right, finite time, and that this time can be read off the equations themselves. The resulting model reveals how each jolt advances or delays the rhythm, and it predicts from this geometry the onset of chaos. Knowing how long a system remembers opens a route to simple, predictive models of noisy rhythms, from clouds to climate, without recourse to data.}
\end{quotation}

\tableofcontents

\section{Introduction}
Delay equations describe systems whose rate of change depends on their past, and it is a common trait of such systems that a steady state gives way to a sustained oscillation, through a Hopf bifurcation, as the delay becomes long enough \cite{Hale_Lunel93,Diekmann_al95}. These delay-induced oscillations are, however, too regular when compared with those observed in nature, which has motivated the search for stochastic perturbations able to turn them into oscillatory patterns endowed with a rich temporal variability \cite{Chekroun_al22SciAdv}. The way a limit cycle responds to such perturbations is organized by its isochrons, namely the sets of initial states that lead to rhythms synchronous in asymptotic time \cite{Winfree1974,guckenheimer1975isochrons,winfree1980geometry,izhikevich2007dynamical}. When the isochrons are sufficiently twisted, kicks that send neighboring states to different amplitudes also send them to different phases, so that, as these states relax toward the cycle, the organization they form is stretched along it and folded back onto itself. The repetition of these stretch-and-fold actions in the course of time is the mechanism behind shear-induced chaos \cite{wang2001strange,wang2003strange,lin2008shear,Young2016}, whose signature on stochastic normal forms of the Hopf bifurcation, a leading Lyapunov exponent that becomes positive, was evidenced in \cite{wieczorek2009stochastic} and has been established in \cite{doan2018hopf,engel2019bifurcation,breden2023computer}.

It was shown in \cite{Chekroun_al22SciAdv} how to carry this mechanism over to delay equations. The approach adopted therein consists of designing the stochastic forcing from the Stuart--Landau equation that governs the critical mode near the onset of oscillations, as obtained by Galerkin--Koornwinder (GK) approximation \cite{CGLW16,chekroun2020efficient,chekroun2024effective} and center-manifold (CM) reduction \cite{guckenheimer1983nonlinear,crawford1991introduction}, and of lifting this forcing to the space of histories, where the delay equation takes the form of a transport problem. The design combines {\it state-dependent random jumps}, which bend the isochrons further, with a white noise that spreads the amplitudes, and it leads to snapshot attractors \cite{romeiras1990multifractal,csg11,bodai2011} whose horseshoe-like striations evoke the turbulent transport of a passive tracer \cite{aref1984stirring}, together with a temporal variability close to that of high-end cloud simulations  \cite{Chekroun_al22SciAdv}. In that study, the Stuart--Landau equation is the drawing board on which chaos is designed, while the response itself is computed from the delay equation. The success of the design raises in turn a natural question, which motivates the present work: since the forcing acts along the critical mode only, how much of the nonlinear stochastic response of the delay equation is already contained in the dynamics of that mode?

Answering this question is a problem of mode reduction, in which the delay equation, whose state is an entire history, is to be replaced by an equation for the amplitude of its critical mode alone, the other modes being slaved to it. It calls for a planar model of higher accuracy than what suffices to a design. The isochrons must be placed correctly, for they decide what each kick does to the phase; the map that lifts the critical amplitude back to a history must account for the harmonics by which the rain distorts the oscillation; and both must remain accurate when the kicks, being strong and frequent, displace the cycle around which the reduction is built. We show in this article that these requirements are met by Backward--Forward (BF) normal forms. In the BF approach, introduced by the authors and collaborators in \cite{CLW15_vol1,CLW15_vol2,CLM20_closure}, the variables to be parameterized are obtained by integrating the resolved ones backward in time and the unresolved ones forward, over a finite horizon that measures the memory with which the latter respond to the former, and it is on this memory that the reduction to the critical mode will be shown to hinge. This approach has served to anticipate higher-order critical transitions \cite{chekroun2023optimal}, as well as transitions triggered by jump processes \cite{chekroun2025unravel}. It is brought here to delay equations in closed form, from the characteristic function and the fundamental solution of the equation. In that respect, the present work complements our earlier reductions based on GK approximations, whether aimed at the analysis of Hopf bifurcations in cloud-rain delay models \cite{chekroun2020efficient} or of saddle-node bifurcations of periodic orbits in the  El Ni\~no--Southern Oscillation delay model of Suarez and Schopf  \cite{chekroun2024effective}.

 The present work departs in a fundamental way from these earlier contributions in the way the constitutive parameters of the BF normal form, namely its memory horizons and thus its coefficients, are determined. In \cite{CLM20_closure,chekroun2023optimal,chekroun2025unravel}, the horizons are optimized on solutions of the full system, by minimizing a least-squares parameterization defect along trajectories. We introduce here a sharper criterion, which rests on the geometry of the nonlinear dynamics rather than on its trajectories or on low-order statistics. This {\it attractor matching principle} requires that a BF normal form of low order match the limit cycle, with its amplitude and its frequency, predicted by a CM normal form of higher order (Section~\ref{Sec_match}). As both normal forms follow from the equation itself, the principle dispenses with any integration of the delay equation. It is given here the form of a theorem, which constitutes the main result of this article (Theorem~\ref{Thm_match}). The theorem guarantees that matching horizons exist, reduces their determination to two scalar equations solved one after the other (Eqs.~\eqref{Eq_match} and \eqref{Eq_T_select}) and specifies how the memory must depend on the amplitude of the oscillation for the reduced equation to agree with the CM normal form of higher order up to the cycle; see Eq.~\eqref{Eq_sd}.

 Although Theorem~\ref{Thm_match} is stated near the onset of the oscillation, where these properties can be established, the principle is in no way confined to this vicinity. In the regime explored in this article, the oscillation lies far enough from its onset for its limit cycle to take the egg shape of Fig.~\ref{Fig_cycle}(a), about which the Stuart--Landau equation errs by more than a third of the enclosed area (Table~\ref{Tab_det}), and yet the BF normal form predicted by Theorem~\ref{Thm_match} can hardly be distinguished there from the delay equation. Nor does attractor matching merely restate a CM normal form of higher order in other terms, since the information of higher order enters only through the amplitude and the frequency of a cycle (Eq.~\eqref{Eq_match}) and is carried by an equation whose structure is that of the cubic normal form of the Hopf bifurcation \cite{guckenheimer1983nonlinear,crawford1991introduction}, Eq.~\eqref{Eq_K}. The coefficients of this equation are built from the slaved response at second order (Eq.~\eqref{Eq_WBF}) which, when applied to the cloud--rain model of \cite{koren2011aerosol,koren2017exploring}, takes the meaning of the memory that the cloud keeps of its own rain (Section~\ref{Sec_BF}). Once its horizons are optimized according to the matching criterion of Theorem~\ref{Thm_match}, this equation matches the limit cycle of the quintic CM normal form (Eq.~\eqref{Eq_quintic}) with a nonlinearity that remains cubic, while letting the horizons depend on the amplitude (Eq.~\eqref{Eq_BF_sdT}) improves in addition the relaxation toward the cycle at the price of a single coefficient.

That accuracy of higher order be reached at low order is not a matter of elegance alone, as the optimal control of nonlinear systems makes clear. Reduced models are there a privileged route to (sub)optimal controllers, since Galerkin approximations of a controlled equation converge at the level of the value function for a broad class of nonlinear problems and cost functionals \cite{chekroun2017galerkin}. They deliver nearly optimal controls from a handful of modes, either in open-loop form through the Pontryagin maximum principle (PMP) \cite{chekroun2020optimal}, or in feedback form through the Hamilton--Jacobi--Bellman (HJB) equation of the reduced system, as demonstrated for delay equations near a Hopf bifurcation \cite{chekroun2018galerkin}. 

When the neglected modes feed back on the controlled ones, the reduced system must carry a parameterization of these modes, which the finite-horizon parameterizing manifolds obtained from BF systems have provided \cite{chekroun2015finite,chekroun2016post}, albeit with a horizon that remained a free parameter. One may then ask why such a design should not simply rely on a CM normal form of higher order, which reaches a comparable accuracy on the cycle (Table~\ref{Tab_det}). The answer lies in the cost of the reduced control problem itself, which is set not only by the dimension of the reduced state space but also by the polynomial degree of its vector field. The HJB equation is indeed a fully nonlinear first-order equation whose Hamiltonian inherits the nonlinearity of the reduced dynamics. As such,  raising this degree steepens the vector field away from the cycle, which in turn stiffens the characteristics, tightens the stability constraints of the numerical schemes on a given computational domain, and lengthens the polynomial expansions on which approximate solutions of the HJB equation commonly rely. The same growth affects the adjoint equations of the PMP, and it compounds with the new layer of slaved harmonics and homological equations that each step up the CM hierarchy demands, Eq.~\eqref{Eq_homol}. A BF normal form of low order keeps, by contrast, the reduced control problem at its lowest degree, the accuracy of higher order being carried by a few memory horizons, selected by attractor matching, rather than by additional monomials.

It is with this economy that we address the problem that motivates the present work, namely the prediction of the response of the delay equation to random jumps. This response is a genuinely nonlinear one, as the forcing does not merely perturb the statistics of the oscillation but carries the dynamics from a limit cycle to shear-induced chaos, so that its prediction cannot rest on a linearization about the cycle or its invariant measure \cite{chekroun2025kolmogorov}, nor on the phase reduction that underlies the theory of weakly perturbed oscillators \cite{nakao2016phase,Ashwin2016}, which shear-induced chaos eludes, and requires instead a reduced equation that is faithful to the flow in a whole neighborhood of it. Since the state is, in the transport formulation of the delay equation (Eq.~\eqref{Eq_abstract}) a history over the delay interval on which the jumps act (Eq.~\eqref{Eq_SPDE}), the effect of each jump on the critical mode must be read through the map that relates a history to the reduced variable, which the BF construction supplies together with the reduced equation; see Eqs.~\eqref{Eq_BF_lift} and \eqref{Eq_chi}. As each jump displaces moreover the state away from the cycle, the phase with which the state returns, and thereby the stretching and folding that the repetition of jumps produces \cite{Chekroun_al22SciAdv}, is decided by the isochrons (Section~\ref{Sec_iso}), on which the whole prediction thus hinges.

The most telling outcome of this construction is accordingly the reconstruction of these isochrons. Already for ordinary differential equations, isochrons are known in closed form in very few instances, and their computation away from the cycle remains a challenge \cite{Ashwin2016}, which has been addressed by forward integration once the isochrons are recognized as the level sets of an eigenfunction of the Koopman operator \cite{Mauroy2012,mauroy2014global}. For a delay equation, these are moreover sets of histories, thus infinite-dimensional objects that are accessible in general only by integrating the equation from a large number of initial histories until each of them has settled on the cycle. The BF normal form delivers them, for the histories slaved to the critical mode, from an explicit formula (Eq.~\eqref{Eq_iso}), the isochrons of a planar
equation being transported to the space of histories by the lift, Eq.~\eqref{Eq_A_lift}. As shown in Fig.~\ref{Fig_iso}, the curves thus obtained lie on those computed from the delay equation all the way from the vicinity of the steady state to the egg-shaped limit cycle, and they remain close to them beyond it, whereas the Stuart--Landau equation, although it bends its isochrons by nearly the right amount, attaches them to the wrong places of the cycle and thereby misreads the phase before any kick is applied. 
This success was not granted in advance, since attractor matching involves
the limit cycle only, whereas the isochrons describe the flow around it.
The memory needed to restore the cycle, once allowed to vary with the
amplitude of the oscillation, is thereby shown to restore as well the way in
which the perturbations of the cycle are remembered. Therein lies the reason
why the reduced equation can be trusted under forcing, for the phase shift
caused by each kick is read off the isochrons, and the accumulation of these
shifts produces the stretching and folding from which noise-driven chaos and
the striations of the snapshot attractors emerge.

 This nonlinear stochastic response is, remarkably, predicted without data. Reduced models of forced nonlinear systems are often calibrated on solutions of the system that they are meant to replace, so that their skill is difficult to separate from the information contained in these solutions, in particular when the forcing is changed. No such calibration is needed here, as the linear part, the memory horizons, the lift, and the way in which each kick enters the reduced equation are all computed from the coefficients of the delay equation and from the parameters of the forcing. The simulations of the delay equation shown in this article thus serve for verification only, and the agreement reported for the phase speed, the spectra, the Lyapunov exponents and the snapshot attractors (Sections~\ref{Sec_chaos} and \ref{Sec_snap}) is a genuine prediction, made with the same formulas for all the noise intensities considered.

The article is organized as follows. Section~\ref{Sec_model} recalls the cloud--rain delay equation, its critical mode, and its formulation as a transport problem. Section~\ref{Sec_CM} is devoted to the CM normal forms and to the physical origin of the shape of the limit cycle. The BF system associated with the transport problem is introduced in Section~\ref{Sec_BF}, where it is solved explicitly and where the slaved response is interpreted in terms of rain and memory. This section closes with the isochrons of the resulting BF normal form, compared with those of the delay equation, and Section~\ref{Sec_iso} examines the response to a single kick. The stochastic forcing is specified in Section~\ref{Sec_jump}, in which its mean effect is incorporated into the normal form, and the resulting noise-driven chaos is analyzed in Section~\ref{Sec_chaos} from the viewpoint of spectra and Lyapunov exponents, and in Section~\ref{Sec_snap} from that of snapshot attractors.

\section{The cloud--rain delay equation and its critical mode}\label{Sec_model}
\subsection{Model}
The cloud--rain delay equation \cite{koren2011aerosol,koren2017exploring} is a budget for the depth of a cloud column, in which the environment rebuilds the cloud while rain depletes it. In physical units, the depth $H$ of the column at time $t$ obeys
\be\label{Eq_h_dim}
\frac{{\rm d}H}{{\rm d}t}=\frac{H_0-H}{t_{\rm r}}-\frac{\gamma}{\sqrt{N}}\,H^2(t-t_{\rm d}).
\ee
The first term restores the column toward its carrying capacity $H_0$, the largest depth that the environment can sustain in the absence of rain, over the recovery time $t_{\rm r}$. The second term is the depletion by rain. It grows with the square of the cloud depth, since deeper clouds hold more water and rain more efficiently, and it weakens with the concentration $N$ of cloud droplets, which serves as a proxy for the aerosol \cite{koren2011aerosol}, since a cloud fed by more aerosol particles distributes its water over more numerous and smaller droplets, which collide and coalesce less readily, the constant $\gamma$ setting the overall rain efficiency. The delay $t_{\rm d}$ is the time that collision and coalescence need to convert cloud droplets into raindrops, so that the rain falling now was prepared by the cloud that existed a time $t_{\rm d}$ earlier.

Measuring the depth in units of $H_0$, that is with $h=H/H_0$, and time in units of $t_{\rm r}$, turns Eq.~\eqref{Eq_h_dim} into
\be\label{Eq_h}
\dot h=1-h-\tfrac1\mu\,h^2(t-\tau),
\ee
in which all the physical parameters act through the two numbers
\be\label{Eq_mu_tau}
\mu=\frac{H_0/t_{\rm r}}{\gamma H_0^2/\sqrt{N}},\qquad \tau=\frac{t_{\rm d}}{t_{\rm r}}.
\ee
The parameter $\mu$ is the ratio of the rate at which the environment rebuilds a depleted cloud toward its carrying capacity to the rate at which rain would thin a cloud that fills this capacity. It is thus large for polluted or shallow clouds, which rain little, and small for clean or deep clouds, for which rain is a strong sink. The parameter $\tau$ compares in turn the two clocks of the column, namely the microphysical clock that produces rain and the environmental clock that rebuilds the cloud.

For all its simplicity, this equation is a quantitative model of precipitating clouds. Its parameters have been estimated by Bayesian inversion from large-eddy simulations of stratocumulus, and the equation calibrated in this way produces cycles of cloud growth and decay that are compatible with those of the simulations \cite{lunderman2020estimating}, a conclusion that was recently extended to a suite of simulations spanning a wide range of meteorological conditions \cite{gjini2026evaluation}, although the parameters inferred in this way do not always vary with these conditions as the physics would suggest, which points to processes that a scalar equation may leave out. 
From a modeling viewpoint, the relevance of delay models extends nevertheless
beyond the single column. Stochastic models with a hierarchical delay structure,
arranged in layers to resolve the multiple temporal scales of cloud fields
observed from geostationary satellites, were indeed shown in
\cite{chekroun2026resolving} to reproduce the wave packets that these fields
display, among other organizational features.


Here, in Eq.~\eqref{Eq_h_dim}, the delay is the source of the oscillation, since a cloud that has grown deep keeps deepening until the rain that corresponds to its present depth finally falls, and keeps thinning, for the same reason, after it has become shallow. This recharge--discharge cycle takes place around the steady state $h_*=\frac12(\sqrt{\mu^2+4\mu}-\mu)$, and the departure $h-h_*$ from this state, denoted hereafter by $H$, satisfies
\be\label{Eq_DDE}
\dot H=-H-\alpha H(t-\tau)-\tfrac1\mu H^2(t-\tau),\qquad \alpha=\frac{2h_*}{\mu}.
\ee
From this point on, we thus no longer work in the physical units of Eq.~\eqref{Eq_h_dim} but with this dimensionless formulation, which simplifies the analysis: $H$ is the departure of the depth from its steady state in units of $H_0$, and $t$ is the time in units of $t_{\rm r}$, so that the physical depth is recovered as $H_0(h_*+H)$.

\subsection{Critical mode}
Seeking solutions of the linear part of Eq.~\eqref{Eq_DDE} proportional to $e^{\lambda t}$ leads to the characteristic equation $\Delta(\lambda)=0$, with
\be\label{Eq_char}
\Delta(\lambda)=\lambda+1+\alpha e^{-\lambda\tau},\qquad \Delta'(\lambda)=1-\alpha\tau e^{-\lambda\tau}.
\ee
For $\alpha>1$, a first pair of complex conjugate roots crosses the imaginary axis at
\be\label{Eq_tauc}
\omega_c=\sqrt{\alpha^2-1},\qquad \tau_c=\frac{\arccos(-1/\alpha)}{\omega_c}.
\ee
Denoting by $\lambda$ the root of this pair with positive imaginary part and by $\bar\lambda$ its conjugate, we call critical mode and conjugate mode the two functions of the lag $\theta$ given by
\be\label{Eq_phi}
\phi(\theta)=e^{\lambda\theta},\qquad \bar\phi(\theta)=e^{\bar\lambda\theta},\qquad -\tau\le\theta\le0 .
\ee
Their physical meaning becomes apparent once they are combined into a real history. For a complex amplitude $z=|z|e^{i\vartheta}$, one has
\be\label{Eq_phi_real}
z\phi(\theta)+\bar z\bar\phi(\theta)=2|z|\,e^{\theta{\rm Re}\lambda}\cos\bigl(\vartheta+\theta\,{\rm Im}\lambda\bigr),
\ee
which is the trace left over the last delay by an oscillation of frequency ${\rm Im}\,\lambda$ that is slowly growing, and whose strength and phase at the present time are encoded by $|z|$ and $\vartheta$. The amplitude carried by an arbitrary history $u$ along $\phi$ is provided by the adjoint bilinear form \cite{Hassard_al81,Faria_al95},
\be\label{Eq_proj}
\Pi(u)=\frac{1}{\Delta'(\lambda)}\Bigl[u(0)-\alpha\int_{-\tau}^0e^{-\lambda(\theta+\tau)}u(\theta)\,d\theta\Bigr],
\ee
normalized so that $\Pi(\phi)=1$ and $\Pi(\bar\phi)=0$. In what follows, $\xi(t)$ denotes the critical amplitude of the solution, that is the value of $\Pi$ on the history of $H$ at time $t$.

\subsection{Transport problem and its phase space}
Any delay equation can be recast into a transport problem, for which the unknown $u(t,\theta)$ is the segment of history $H(t+\theta)$, $-\tau\le\theta\le0$ \cite{CGLW16,chekroun2020efficient}. In the case of Eq.~\eqref{Eq_DDE}, this problem reads
\bea\label{Eq_abstract}
\partial_tu&=\partial_\theta u,\qquad -\tau\le\theta<0,\\
\partial_\theta u|_{\theta=0}&=-u(t,0)-\alpha u(t,-\tau)-\tfrac1\mu u^2(t,-\tau),
\eea
and the solution of the delay equation is recovered at the boundary, $H(t)=u(t,0)$. The past of the cloud is thus advected without deformation toward larger lags, whereas the physics of growth and rain enters through the nonlocal and nonlinear condition imposed at $\theta=0$. In the space $\mathcal H=L^2([-\tau,0);\mathbb R)\times\mathbb R$ of histories supplemented by their present value, Eq.~\eqref{Eq_abstract} takes the abstract form $\dot u=\mathcal Au+\mathcal B(u)$, with
\be\label{Eq_AB}
\mathcal Au=\bigl(\partial_\theta u,\,-u(0)-\alpha u(-\tau)\bigr),\quad \mathcal B(u)=\bigl(0,\,-\tfrac1\mu u(-\tau)^2\bigr).
\ee
The functions $\phi$ and $\bar\phi$ defined in Eq.~\eqref{Eq_phi} are the eigenfunctions of $\mathcal A$ associated with $\lambda$ and $\bar\lambda$, which suggests splitting the phase space into two subspaces, each invariant under the linear dynamics,
\bea\label{Eq_split_space}
\mathcal H&=H_{\mathfrak c}\oplus H_{\mathfrak f},\\
H_{\mathfrak c}&=\{z\phi+\bar z\bar\phi,\ z\in\mathbb C\},\\
H_{\mathfrak f}&=\{u\in\mathcal H:\ \Pi(u)=0\}.
\eea
The critical plane $H_{\mathfrak c}$ collects the histories of the form \eqref{Eq_phi_real} and supports the dynamics to be resolved, whereas $H_{\mathfrak f}$ collects the histories deprived of a critical component, along which all the damped modes $e^{\lambda_n\theta}$ develop. We denote by $\Pi_{\mathfrak c}u=\Pi(u)\phi+\overline{\Pi(u)}\,\bar\phi$ and $\Pi_{\mathfrak f}={\rm Id}-\Pi_{\mathfrak c}$ the corresponding projectors, and by $\mathcal A_{\mathfrak c}$ and $\mathcal A_{\mathfrak f}$ the restrictions of $\mathcal A$ to these subspaces.

As in \cite{Chekroun_al22SciAdv}, we take $\mu=0.3$, for which $\alpha=2.786$ and $\tau_c=0.745$. The delay is set to $\tau=0.85$, where $\lambda=0.084+2.356\,i$ while all the other roots have a real part below $-1.4$. A slowly unstable oscillation is then clearly separated from the damped modes, and yet, as shown next, its nonlinear saturation leads to a limit cycle that already departs markedly from a harmonic oscillation.

\section{Center-manifold (CM) normal forms}\label{Sec_CM}
\subsection{Background}
The reduction of a delay equation near a Hopf bifurcation rests on the splitting \eqref{Eq_split_space}, for which the projection is supplied by the formal adjoint equation \cite{Hale_Lunel93,Diekmann_al95}. The first calculations in closed form, due to Kazarinoff, Wan and van den Driessche \cite{Kazarinoff_al78} and to Hassard, Kazarinoff and Wan \cite{Hassard_al81} for scalar equations, and extended to systems by St\'ep\'an \cite{Stepan86}, proceed in two steps, by which the center manifold is approximated first and the reduced ordinary differential equation is then brought to its normal form. Faria and Magalh\~aes \cite{Faria_al95} showed how to merge these steps by computing the normal form directly in the phase space of the delay equation, while other routes have relied on integral averaging \cite{ChowMalletParet77}, the Lyapunov--Schmidt method \cite{Stech85}, or multiple scales \cite{DasChatterjee02,Nayfeh08}. Since the algebra grows quickly with the order of the expansion, these calculations are often delegated to symbolic computation \cite{Campbell_al95,Campbell09} or to dedicated numerical packages \cite{Engelborghs_al02,Bosschaert_al20}.

Another viewpoint consists of approximating the delay equation by a system of ordinary differential equations prior to its reduction, either by pseudospectral collocation \cite{Breda_al16} or by projection onto Koornwinder polynomials \cite{CGLW16}. The latter framework provides an explicit formula for the cubic coefficient of the Hopf normal form \cite[Theorem III.1]{chekroun2020efficient}, on which the noise design of \cite{Chekroun_al22SciAdv} is based, and it extends to the reduction onto center-unstable manifolds, through which local and global bifurcations can be unraveled \cite{chekroun2024effective}.

\subsection{Homological equations on the delay interval}
The approach adopted here borrows from \cite{Faria_al95} the simultaneous computation of the manifold and of its normal form, which we formulate in the language of the parameterization method \cite{cabre2005parameterization,haro2016parameterization} so as to reach high orders without the recourse to a Galerkin truncation. We thus look for a map $W$ that assigns to each complex number $z$ an entire history $W[z]$, that is a function $\theta\mapsto W[z](\theta)$ over the last delay, together with an equation that governs $z$, in the form
\bea\label{Eq_NF}
u(t,\theta)&=W[z(t)](\theta),\\
W[z](\theta)&=\sum_{j+k\ge1}W_{jk}(\theta)\,z^j\bar z^k,\quad W_{10}=\phi,\ W_{01}=\bar\phi,\\
\dot z&=z\,g(|z|^2),\quad g(s)=\lambda+g_1s+g_2s^2+\cdots
\eea
In the notation $W[z](\theta)$, the lag $\theta$ is the variable of the transport problem, whereas $z$ is a parameter, which selects one history among a two-dimensional family. Its meaning can be read from the leading terms, $z\phi+\bar z\bar\phi$, which form the history \eqref{Eq_phi_real}: the modulus $|z|$ tells how strongly the cloud oscillates, and the argument of $z$ the stage that it has reached in its cycle of recharge and depletion. The terms of higher degree deform this history, as rain distorts the oscillation, while leaving its label unchanged. When the cloud evolves, its history moves on the surface described by $W$ in the space of histories, and $z(t)$ is the coordinate of this moving point, so that the motion of a point in the plane accounts for the evolution of a whole past.

The last line of Eq.~\eqref{Eq_NF} is the generic expansion of the amplitude equation, whose coefficients are yet to be determined. Its form reflects the invariance of the delay equation under time translation, by which the growth rate ${\rm Re}\,g$ and the rotation rate ${\rm Im}\,g$ of the oscillation can be made to depend on its strength but not on its phase, provided that the monomials in $z$ and $\bar z$ which contradict this property are absorbed in $W$. The coefficients $g_1,g_2,\dots$ and the functions $W_{jk}$ are then obtained together. The latter may be viewed as ``spatial'' modes in the variable $\theta$, each of them attached to one monomial $z^j\bar z^k$, onto which the dynamics of the transport problem \eqref{Eq_abstract} is ``projected'': the partial differential equation is thereby converted into a sequence of linear problems in $\theta$, and the coefficients $g_k$ are the numbers for which these problems are solvable.

To derive this sequence, we insert $u=W[z(t)]$ into $\dot u=\mathcal Au+\mathcal B(u)$. The chain rule, combined with $\dot z=zg$, transforms the time derivative into derivatives with respect to the parameter $z$, and the surface described by $W$ is thus invariant under the dynamics as soon as
\be\label{Eq_invariance}
zg\,\partial_zW[z]+\bar z\bar g\,\partial_{\bar z}W[z]=\mathcal AW[z]+\mathcal B(W[z]).
\ee
The identification of the monomials $z^j\bar z^k$ on both sides leads to the homological equations,
\bea\label{Eq_homol}
(j\lambda&+k\bar\lambda-\mathcal A)W_{jk}+\delta_{j,k+1}\,g_k\,\phi\\
&=-\sum_{m\ge1}\bigl[(j-m)g_m+(k-m)\bar g_m\bigr]W_{j-m,k-m}\\
&\quad-\Bigl(0,\,\tfrac1\mu\sum W_{ab}(-\tau)W_{cd}(-\tau)\Bigr).
\eea
In this equation, the terms $g_mW_{j-m,k-m}$ are those for which $j+k-2m\ge1$, not counted twice when they reduce to $g_k\phi$, and the last sum runs over $a+c=j$ and $b+d=k$, so that the right-hand side involves lower orders only. For the resonant monomials $z|z|^{2k}$, the condition $\Pi(W_{k+1,k})=0$ is imposed. It lifts the indeterminacy of Eq.~\eqref{Eq_homol} at the onset, it selects the coefficient $g_k$, and it confers to $z$ a definite meaning, as $z$ then coincides with the critical amplitude $\xi$ up to nonresonant terms. The hierarchy is solved order by order by Chebyshev collocation in $\theta$.


\subsection{How rain shapes the limit cycle: The profiles $W_{jk}(\theta)$}\label{Sec_profiles}
At second order, neither resonance nor lower-order terms are present in Eq.~\eqref{Eq_homol}, and the sole source is the rain produced by the critical mode one delay earlier. Since $W_{10}(-\tau)=e^{-\lambda\tau}$ and $W_{01}(-\tau)=e^{-\bar\lambda\tau}$, this source is $(0,F_{jk})$ with
\be\label{Eq_Fjk}
F_{11}=-\tfrac2\mu e^{-2\tau{\rm Re}\lambda},\qquad F_{20}=-\tfrac1\mu e^{-2\lambda\tau},
\ee
the factor $2$ in $F_{11}$ coming from the two products, $W_{10}W_{01}$ and $W_{01}W_{10}$, that contribute to $|z|^2$. Setting $m_{jk}=j\lambda+k\bar\lambda$ and recalling the definition \eqref{Eq_AB} of $\mathcal A$, the equation $(m_{jk}-\mathcal A)W_{jk}=(0,F_{jk})$ consists of
\bea\label{Eq_W2bvp}
\partial_\theta W_{jk}&=m_{jk}W_{jk},\qquad -\tau\le\theta<0,\\
(m_{jk}&+1)W_{jk}(0)+\alpha W_{jk}(-\tau)=F_{jk}.
\eea
The first line gives $W_{jk}(\theta)=W_{jk}(0)\,e^{m_{jk}\theta}$. Once this expression is inserted into the second line, one recognizes in the factor of $W_{jk}(0)$ the characteristic function \eqref{Eq_char}, that is $\Delta(m_{jk})W_{jk}(0)=F_{jk}$, and therefore
\bea\label{Eq_W2CM}
W_{11}(\theta)&=\frac{F_{11}}{\Delta(2{\rm Re}\lambda)}\,e^{2\theta{\rm Re}\lambda}=-\frac{2e^{-2\tau{\rm Re}\lambda}}{\mu\Delta(2{\rm Re}\lambda)}\,e^{2\theta{\rm Re}\lambda},\\
W_{20}(\theta)&=\frac{F_{20}}{\Delta(2\lambda)}\,e^{2\lambda\theta}=-\frac{e^{-2\lambda\tau}}{\mu\Delta(2\lambda)}\,e^{2\lambda\theta}.
\eea
It is instructive to read these profiles in terms of rain. Rain depends quadratically on the cloud depth, and therefore an oscillation of the cloud between thick and thin states does not leave its precipitation unchanged on average. The rain gained when the cloud is thick exceeds that lost when it is thin, and the excess, proportional to the square of Eq.~\eqref{Eq_phi_real} evaluated one delay earlier, splits into a steady part proportional to $|z|^2$ and a part that pulsates at twice the frequency of the cloud, proportional to $z^2$. The functions $W_{11}$ and $W_{20}$ are the responses of the cloud to these two parts, recorded along its history. In each of them, the factor on the left of the exponential is the product of a rain rate, $F_{jk}$, by the susceptibility $1/\Delta$ of the cloud at the frequency of the excess rain, whereas the exponential in $\theta$ recounts how the response was built during the last delay.

\begin{figure*}[t]
\centering\includegraphics[width=\textwidth]{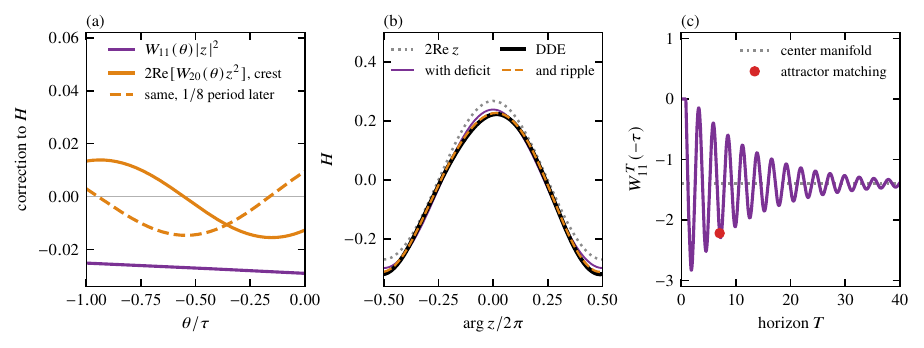}
\caption{{\bf Rain thins the cloud on average and adds a ripple to its oscillation, which gives the limit cycle its shape, and both depend on how long the cloud remembers its past showers.} All panels are for $\tau=0.85$. {\bf Panel (a):} The two corrections of second order that the lift in Eq.~\eqref{Eq_NF} adds to the critical oscillation, along the last delay and at the amplitude of the limit cycle. The mean deficit $W_{11}(\theta)|z|^2$ (purple) is negative and nearly uniform. The ripple $2{\rm Re}[W_{20}(\theta)z^2]$ (orange) oscillates at twice the frequency of the cloud; it is shown when the critical oscillation is at its crest (solid) and one eighth of a period later (dashed). The profiles are given by Eq.~\eqref{Eq_W2CM}. {\bf Panel (b):} Limit cycle over one period, rebuilt term by term. The critical oscillation $2{\rm Re}\,z$ alone (dotted) is symmetric, and exceeds the crest of the delay equation (DDE, black). The mean deficit (purple) lowers it as a whole, and the ripple (dashed orange) flattens the crest and deepens the trough, after which the cycle of the delay equation is recovered. {\bf Panel (c):} Mean deficit read by the rain, which responds to the cloud one delay earlier, when the cloud retains only the showers of the last $T$ units of time. This quantity, $W^T_{11}(-\tau)$ in Eq.~\eqref{Eq_WBF}, oscillates with $T$ and tends to the center-manifold value $W_{11}(-\tau)$ (dotted) as the memory becomes infinite. A finite memory may thus deepen the deficit read by the rain, and the red dot marks the horizon $T_0$ for which the BF normal form matches the limit cycle of the quintic CM normal form (Theorem~\ref{Thm_match}).}\label{Fig_profiles}
\end{figure*}

The first profile, $W_{11}(\theta)$, is real, negative, and nearly uniform in $\theta$ (Fig.~\ref{Fig_profiles}a). It represents a mean deficit of the cloud, which has thinned under the additional rain caused by its own oscillation, and which, as seen from its slight inclination, deepens in time at the pace at which this oscillation grows. The second profile, $W_{20}(\theta)$, is complex and turns by nearly two thirds of a full rotation across the delay interval. It represents a ripple superimposed on the main oscillation, whose magnitude is limited by the inertia of the cloud, which has little time to respond to rain bursts occurring twice per period, and whose argument sets the instant of the cycle at which the ripple thins or thickens the cloud. At $\theta=0$, this argument is such that the ripple opposes the oscillation at its crest and reinforces it at its trough.

These two effects suffice to explain the shape of the limit cycle, as Fig.~\ref{Fig_profiles}(b) shows by adding them one at a time to the critical oscillation. The mean deficit shifts the whole cycle toward thinner clouds. The ripple then flattens the crest and hollows out the trough, while advancing the latter, with the consequence that the cloud thins in less time than it takes to rebuild. These asymmetries, between thick and thin states on one hand, and between depletion and recovery on the other, are what gives to the cycle its egg shape in the plane $(H(t-\tau),H(t))$, and the reconstruction is at this stage already close to the solution of the delay equation.

The same profiles govern the saturation of the oscillation, since the rain that falls at time $t$ reads the cloud one delay earlier, and thus the slaved response through its value at $\theta=-\tau$ only. The deficit, through its value $W_{11}(-\tau)$ at this lag, thins the cloud from which the rain is formed, and thereby weakens the delayed feedback that sustains the oscillation. This channel is responsible for most of the damping carried by the cubic coefficient $g_1$, whereas the ripple, through its value $W_{20}(-\tau)$, exerts its influence mostly on the phase: together with the deficit, it slows down the oscillation as its amplitude increases, and is in this way a source of twist for the isochrons.

\begin{figure*}[t]
\centering\includegraphics[width=\textwidth]{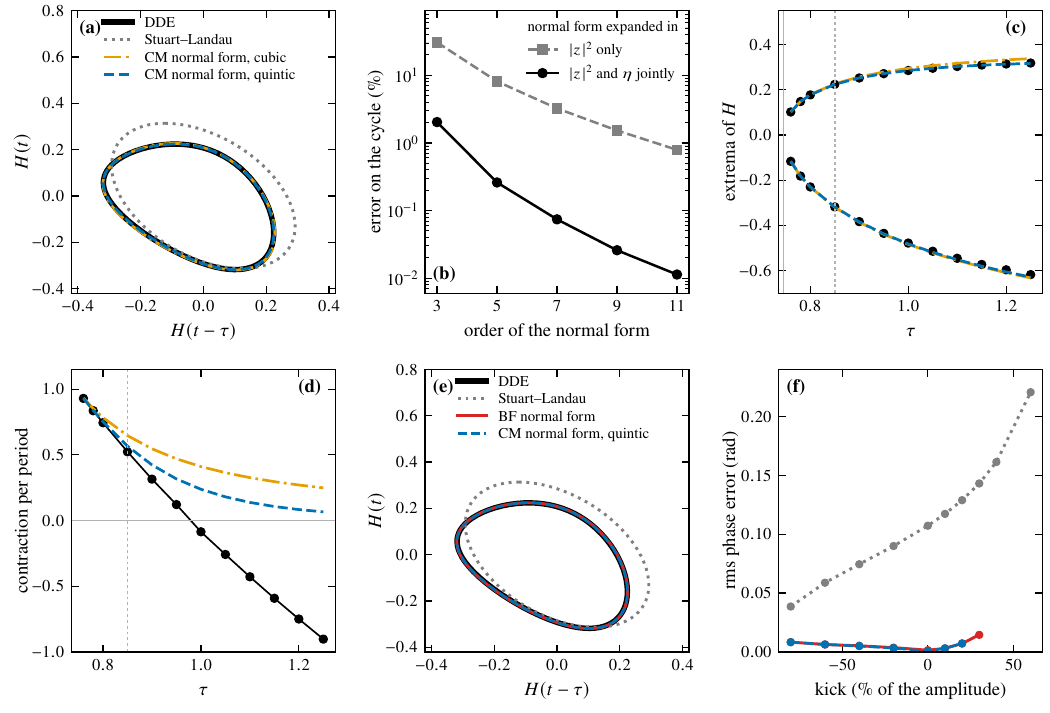}
\caption{{\bf A planar equation captures the limit cycle of the delay equation and its response to a kick, once saturation by rain and the slaved response are accurately accounted for.} {\bf Panel (a):} Limit cycle at $\tau=0.85$. The Stuart--Landau equation \eqref{Eq_SL} draws a centered ellipse that is too wide, whereas the CM normal forms \eqref{Eq_trunc_eta}, cubic ($q=1$) and quintic ($q=2$, Eq.~\eqref{Eq_quintic}), recover the egg shape of the cycle of the delay equation (DDE). {\bf Panel (b):} This accuracy rests on the way the amplitude equation and the lift in Eq.~\eqref{Eq_NF} are truncated. The error is the area enclosed between the reduced and the true cycle, relative to the area of the latter, at $\tau=0.85$. Gray squares: reduced equation in $z$ alone, Eq.~\eqref{Eq_trunc_z}, with coefficients computed at the actual delay. Black circles: reduced equation in $z$ and in the relative distance to the onset $\eta$, Eq.~\eqref{Eq_trunc_eta}, namely the CM normal forms shown in the other panels. {\bf Panels (c), (d):} Range of validity of a planar description as the delay increases; circles, delay equation, and other lines as in panel (a). The extrema of $H$ on the cycle (c) are well predicted far from the onset (solid vertical line), whereas the leading nontrivial Floquet multiplier (d), that is the factor by which a small perturbation of the cycle is multiplied after one period, becomes negative for the delay equation, which no planar autonomous equation can reproduce. The delay $\tau=0.85$ (dashed vertical line) lies before this change. {\bf Panel (e):} Limit cycle at $\tau=0.85$ of the BF normal form (red), derived in Section~\ref{Sec_BF} and consisting of Eq.~\eqref{Eq_sd} and of the lift \eqref{Eq_A_lift}. It has the amplitude and the frequency of the cycle of the quintic CM normal form \eqref{Eq_quintic}, from which it is hardly distinguishable. In the BF equation, $\lambda$ and $\mathcal K(\infty)=g_1$ are taken at the actual delay, without expansion in $\eta$, which enters through the cycle of Eq.~\eqref{Eq_quintic} used for the matching, and through the lift. {\bf Panel (f):} Error of the predicted asymptotic phase, after a kick that changes the amplitude of the critical mode by the percentage shown; root mean square over $16$ phases of the cycle, lines as in panel (e). The BF normal form retains its accuracy away from the cycle, while the error of the Stuart--Landau equation, already present without a kick, grows with the amplitude reached. A curve is interrupted at the first kick for which, at one of the $16$ phases at least, the kicked amplitude $\xi$ no longer determines $z$, because the determinant \eqref{Eq_J} of the map $z\mapsto\xi$ vanishes.}\label{Fig_cycle}
\end{figure*}

\subsection{From the Stuart--Landau equation to higher orders}
When only the critical mode is retained in the lift, and the cubic term in the vector field, Eq.~\eqref{Eq_NF} reduces to the Stuart--Landau equation
\be\label{Eq_SL}
\dot z=\lambda z+g_1|z|^2z,\qquad H=2\,{\rm Re}\,z,
\ee
whose cubic coefficient follows from the homological equation of the monomial $z^2\bar z$. For $(j,k)=(2,1)$, the only products that contribute to the rain are $W_{10}W_{11}$ and $W_{01}W_{20}$, each counted twice, and Eq.~\eqref{Eq_homol} reads
\bea\label{Eq_W21}
&(2\lambda+\bar\lambda-\mathcal A)W_{21}+g_1\phi\\
&=\Bigl(0,-\tfrac2\mu\bigl[e^{-\lambda\tau}W_{11}(-\tau)+e^{-\bar\lambda\tau}W_{20}(-\tau)\bigr]\Bigr).
\eea
We apply $\Pi$ to both sides. The adjoint form satisfies $\Pi(\mathcal Au)=\lambda\Pi(u)$, and by Eq.~\eqref{Eq_proj} it maps a source concentrated at $\theta=0$ to
\be\label{Eq_Pi_source}
\Pi\bigl((0,c)\bigr)=\frac{c}{\Delta'(\lambda)} .
\ee
Since $\Pi(W_{21})=0$ and $\Pi(\phi)=1$, the unknown $W_{21}$ disappears, and there remains
\bea\label{Eq_g1}
g_1&=-\frac{2}{\mu\Delta'(\lambda)}\bigl[e^{-\lambda\tau}W_{11}(-\tau)+e^{-\bar\lambda\tau}W_{20}(-\tau)\bigr]\\
&=\frac{2}{\mu^2\Delta'(\lambda)}\Bigl[\frac{2\,e^{-(3\lambda+2\bar\lambda)\tau}}{\Delta(2{\rm Re}\lambda)}+\frac{e^{-(4\lambda+\bar\lambda)\tau}}{\Delta(2\lambda)}\Bigr],
\eea
where the second line results from Eq.~\eqref{Eq_W2CM}. The cubic coefficient is thus known explicitly from the critical root $\lambda$, and at the delay considered here it takes the value $g_1=-(3.43+1.73\,i)$. The limit cycle of Eq.~\eqref{Eq_SL} has the right frequency, but as shown in Fig.~\ref{Fig_cycle}(a), it draws an ellipse centered at the steady state, for lack of the mean deficit and of the ripple just described, and its amplitude exceeds that of the delay equation by $14\%$, which indicates that the saturation by rain is underestimated.

Higher orders remedy both defects at a pace that depends critically on how the expansion is organized. The most direct way consists of computing the coefficients $\lambda,g_1,g_2,\dots$ at the actual delay $\tau$, and of truncating the amplitude equation and the lift of Eq.~\eqref{Eq_NF} at a given degree in $z$ and $\bar z$, which gives at order $2q+1$
\bea\label{Eq_trunc_z}
\dot z&=z\sum_{m=0}^{q}g_m(\tau)\,|z|^{2m},\qquad g_0=\lambda,\\
W[z]&=\sum_{j+k\le2q+1}W_{jk}(\cdot\,;\tau)\,z^j\bar z^k,
\eea
where the dependence on the delay is made explicit. This procedure treats, however, two quantities of the same magnitude on a different footing. Near the onset of oscillations, the growth rate ${\rm Re}\,\lambda$ and the squared amplitude of the cycle vanish together, as the latter is the amplitude at which rain balances the former, so that a power of the distance to the onset counts as much as a power of $|z|^2$. The coefficients computed at $\tau$ retain all the powers of the former, while the truncation discards the powers of the latter by which they should be balanced. The balance is restored by deriving a reduced equation in the two variables $z$ and $\eta$, where time is measured in units of the delay and
\be\label{Eq_eta}
\eta=\frac{\tau-\tau_c}{\tau},
\ee
is the distance to the onset relative to the actual delay, so that $\tau=\tau_c/(1-\eta)$. 
To this end, the coefficients $\tau g_m$ and the profiles $W_{jk}$, the latter as functions of $\theta/\tau$, are themselves expanded in powers of $\eta$, with coefficients denoted by $c_{im}$ and $W^{(i)}_{jk}$. On the cycle, the growth of the critical mode, ${\rm Re}\,c_{10}\,\eta$ at leading order, is balanced by its depletion through rain, ${\rm Re}\,c_{01}|z|^2$, so that
\be\label{Eq_s_eta}
|z|^2=\frac{{\rm Re}\,c_{10}}{|{\rm Re}\,c_{01}|}\,\eta+O(\eta^2),
\ee
with a ratio equal to $0.155$ for the values \eqref{Eq_cim} given below. Since $|z|^2$ is thus proportional to $\eta$ on the cycle, at leading order, the monomials $\eta^i|z|^{2m}$ with the same value of $i+m$ are of the same order of magnitude, and they are retained or discarded together. The CM normal form of order $2q+1$ is then the reduced equation, and the lift, given by
\bea\label{Eq_trunc_eta}
\dot z&=\frac z\tau\sum_{i+m\le q}c_{im}\,\eta^i|z|^{2m},\\
W[z]&=\sum_{2i+j+k\le2q+1}\eta^i\,W^{(i)}_{jk}\,z^j\bar z^k.
\eea
In the cubic case, $q=1$, it consists of $\tau\dot z=(c_{00}+c_{10}\eta+c_{01}|z|^2)z$, and in the quintic one, $q=2$, of
\bea\label{Eq_quintic}
\tau\dot z=\bigl[&c_{00}+c_{10}\,\eta+c_{01}|z|^2\\
&+c_{20}\,\eta^2+c_{11}\,\eta\,|z|^2+c_{02}|z|^4\bigr]z .
\eea
The coefficients are the Taylor coefficients at the onset of $\tau\lambda$ for $c_{i0}$, of $\tau g_1$ for $c_{i1}$, and of $\tau g_2$ for $c_{i2}$. They do not depend on the delay, and take the values
\bea\label{Eq_cim}
c_{00}&=i\,\omega_c\tau_c=1.938\,i,& c_{10}&=0.552+0.497\,i,\\
c_{01}&=-(3.57+1.97\,i),& c_{20}&=0.227+0.183\,i,\\
c_{11}&=5.65+4.44\,i,& c_{02}&=-(48.5+31.6\,i).
\eea
At a given delay, $\eta$ is a number, and Eq.~\eqref{Eq_quintic} takes the form $\dot z=zg^{(5)}(|z|^2)$, with
\bea\label{Eq_g5}
g^{(5)}(s)&=g^{(5)}_0+g^{(5)}_1s+g^{(5)}_2s^2,\\
g^{(5)}_m&=\frac1\tau\sum_{i=0}^{2-m}c_{im}\,\eta^i,\qquad m=0,1,2.
\eea
The two truncations, Eqs.~\eqref{Eq_trunc_z} and \eqref{Eq_trunc_eta}, are compared in Fig.~\ref{Fig_cycle}(b), through the area enclosed between the reduced and the true cycle. With the reduced equation in $z$ and $\eta$, Eq.~\eqref{Eq_trunc_eta}, the error is already of about two percent for the cubic normal form, at least ten times smaller than with the expansion in powers of $|z|^2$ only, and it falls to a fraction of a percent for the quintic one, a level that the latter expansion has not attained at eleventh order. The quintic normal form thus suffices to restore the egg shape of the cycle, as shown in Fig.~\ref{Fig_cycle}(a), and there is little to gain from going beyond this order. The term CM normal form refers in what follows to Eq.~\eqref{Eq_trunc_eta}.

Following the cycle as the delay increases reveals how far a planar description can be carried, and guides the choice of the delay considered in this study. The extrema of the oscillation are predicted by the quintic CM normal form well beyond $\tau=0.85$ (Fig.~\ref{Fig_cycle}c), from which one may be tempted to conclude that the critical mode governs the dynamics throughout. The way in which perturbations relax toward the cycle tells a different story (Fig.~\ref{Fig_cycle}d). The leading nontrivial Floquet multiplier of the delay equation decreases with $\tau$ and becomes negative near $\tau=0.98$, beyond which a perturbed state reaches the cycle by alternating sides from one period to the next. Trajectories of a smooth autonomous planar equation cannot cross one another \cite{coddington1955theory}, so that its multiplier remains positive at any order, and the alternation thus marks the point at which the damped modes take an active part in the relaxation. This distinction matters for our purpose, since the response to a succession of kicks is decided by the relaxation toward the cycle at least as much as by the cycle itself. At $\tau=0.85$, the multiplier is still positive and the quintic CM normal form approximates it to within a tenth. This delay accordingly offers a setting in which the oscillation is nonlinear enough to defeat the Stuart--Landau equation, while its relaxation is still governed by the critical mode, and it is therefore well suited to assess what a planar equation may capture of a stochastic response.

\section{Backward--Forward normal forms}\label{Sec_BF}
\subsection{Background}
BF systems were introduced in \cite{CLW15_vol1,CLW15_vol2} to derive explicit approximation formulas for stochastic invariant manifolds and, beyond these, for parameterizing manifolds, which are not required to be invariant but to reduce the part of the unresolved variables left unexplained by the resolved ones. They elaborate on the backward integration by which Da Prato and Debussche constructed stochastic inertial manifolds over an infinite horizon \cite{daPrato1996}, and they revealed that a finite horizon has a virtue of its own, first exploited in the optimal control of nonlinear parabolic equations \cite{chekroun2015finite,chekroun2016post}. The horizon was then recast in \cite{CLM20_closure} as the parameter of a variational problem, whose solution, the optimal parameterizing manifold, minimizes a least-squares parameterization defect and coincides with the center manifold under appropriate spectral conditions, as the horizon becomes infinite. This variational approach has since been extended to time-dependent forcing, in order to anticipate tipping points and higher-order critical transitions \cite{chekroun2023optimal}, and to systems driven by jump processes \cite{chekroun2025unravel}.

While the horizons are learned in these works from solutions of the full
system, and are thus data-driven, the attractor matching criterion introduced
here (Section~\ref{Sec_match}) is entirely data-free, as it extracts them from
the equation itself.
The idea is to require that a BF normal form of low order match the limit cycle predicted by the CM normal form of the next order, so that the information brought by the higher order is converted into a memory. We first describe the BF system from which this memory originates.

\subsection{The BF system associated with the transport problem \eqref{Eq_abstract}}
A center manifold expresses the state of the damped modes as a function of that of the critical mode, once the former have had an infinite time to adjust to the latter. The BF approach grants them instead a finite time $T$. Its formulation involves the three operators through which the transport problem acts on the two subspaces of Eq.~\eqref{Eq_split_space}. On the critical plane, $\mathcal A$ reduces to
\be\label{Eq_Ac}
\mathcal A_{\mathfrak c}(z\phi+\bar z\bar\phi)=\lambda z\phi+\bar\lambda\bar z\bar\phi,
\ee
and it makes the critical oscillation grow and rotate. On $H_{\mathfrak f}$, the restriction $\mathcal A_{\mathfrak f}$ still acts as in Eq.~\eqref{Eq_AB}, $\mathcal A_{\mathfrak f}q=(\partial_\theta q,-q(0)-\alpha q(-\tau))$, but on histories with $\Pi(q)=0$, along which all the exponents $\lambda_n$ are damped. The rain, $\mathcal B(p)=(0,-\frac1\mu p(-\tau)^2)$, excites both subspaces, and in view of Eq.~\eqref{Eq_Pi_source} its part directed along $H_{\mathfrak f}$ is
\be\label{Eq_PfB}
\Pi_{\mathfrak f}\mathcal B(p)=\Bigl(0,-\frac{p(-\tau)^2}{\mu}\Bigr)+\frac{p(-\tau)^2}{\mu}\Bigl[\frac{\phi}{\Delta'(\lambda)}+\frac{\bar\phi}{\overline{\Delta'(\lambda)}}\Bigr].
\ee
Given a critical state $X\in H_{\mathfrak c}$ observed at time $t$, the BF system associated with the transport problem \eqref{Eq_abstract} consists of the two equations
\bea\label{Eq_BF_std}
\frac{dp}{ds}&=\mathcal A_{\mathfrak c}\,p,& p(t)&=X\in H_{\mathfrak c},\\
\frac{dq}{ds}&=\mathcal A_{\mathfrak f}\,q+\Pi_{\mathfrak f}\,\mathcal B(p),& q(t-T)&=0\in H_{\mathfrak f},
\eea
for $s\in[t-T,t]$. The first equation is integrated backward from $X$, and reconstructs the critical oscillation that led to the state observed. The second is integrated forward, from a slaved component at rest, and accumulates the response to the rain triggered by this oscillation. The slaved component found at time $t$ is thus a function of $X$ alone, which defines the manifold
\bea\label{Eq_Phi}
\Phi_T&:\ H_{\mathfrak c}\longrightarrow H_{\mathfrak f},\\
\Phi_T[X]&=\int_0^Te^{s\mathcal A_{\mathfrak f}}\,\Pi_{\mathfrak f}\,\mathcal B\bigl(e^{-s\mathcal A_{\mathfrak c}}X\bigr)\,ds ,
\eea
whose limit as $T\to\infty$ is the quadratic approximation of the center manifold \cite{CLM20_closure}.

Since rain acts at the boundary $\theta=0$ only, the transport problem allows for rewriting this system in terms of scalar unknowns. With $X=z\phi+\bar z\bar\phi$, and $\phi$, $\bar\phi$ the critical and conjugate modes \eqref{Eq_phi}, the backward equation reduces to one equation for a complex amplitude $\zeta(s)$, and the forward one to a linear delay equation for a real variable $Q(s)$, driven by the rain that the critical oscillation formed one delay earlier,
\be\label{Eq_BF_DDE}
\boxed{
\begin{aligned}
\frac{d\zeta}{ds}&=\lambda\zeta,\qquad \zeta(t)=z,\\
\frac{dQ}{ds}&=-Q-\alpha Q(s-\tau)-\frac1\mu\Bigl[2\,{\rm Re}\bigl(e^{-\lambda\tau}\zeta(s)\bigr)\Bigr]^2,\\
Q(s)&=0\ \ \text{for}\ s\le t-T.
\end{aligned}}
\ee
The history $q(\theta)=Q(t+\theta)$ is the slaved response of the cloud at time $t$.

As the rain excites the critical and the damped modes at once, the forward variable of Eq.~\eqref{Eq_BF_DDE} evolves in the whole space $\mathcal H$, and it decomposes at time $t$ into
\be\label{Eq_q_split}
q=\Pi_{\mathfrak f}\,q+\Pi_{\mathfrak c}\,q,\qquad \Pi_{\mathfrak f}\,q=\Phi_T[X].
\ee
Its component in $H_{\mathfrak f}$ is the BF manifold \eqref{Eq_Phi}. Its component in $H_{\mathfrak c}$ describes the back-reaction of the rain on the critical oscillation, whose amplitude becomes
\be\label{Eq_xi_z}
\xi=z+\Pi(q).
\ee
In the limit of an infinite horizon, Eq.~\eqref{Eq_xi_z} is the change of variables by which the nonresonant quadratic terms are eliminated in normal form theory. The forward integration thus endows this change of variables with a memory, on the same footing as the manifold, and we will see that this is where the memory useful to the reduction is to be found. Table~\ref{Tab_nav} summarizes the correspondence with the general BF framework.

\begin{table}[t]
\caption{Elements of a BF reduction, and their expression for the transport problem \eqref{Eq_abstract}.}\label{Tab_nav}
\begin{ruledtabular}
\begin{tabular}{ll}
BF reduction & Cloud--rain delay equation\\\hline
Phase space $\mathcal H$ & histories on $[-\tau,0]$\\
Resolved, $H_{\mathfrak c}$ & $z\phi+\bar z\bar\phi$, with $\phi=e^{\lambda\theta}$\\
Unresolved, $H_{\mathfrak f}$ & histories with $\Pi(u)=0$\\
Backward variable $p$ & $\zeta(s)=e^{\lambda(s-t)}z$\\
Forward variable $q$ & $Q(s)$, linear delay equation\\
Manifold $\Phi_T$ & Eq.~\eqref{Eq_Phi_explicit}\\
Channels & $|z|^2$ (horizon $T_0$), $z^2$ (horizon $T_2$)
\end{tabular}
\end{ruledtabular}
\end{table}

\subsection{Explicit solution and its physical reading}
The solution of the BF system is expressed by means of the fundamental solution $G_0(t)$ of the linear delay equation, that is the response of the cloud to a unit impulse of growth received at $t=0$, with $G_0=0$ for $t<0$. The square in Eq.~\eqref{Eq_BF_DDE} is the sum of a mean part, $2e^{-2\tau{\rm Re}\lambda}|\zeta|^2$, and of a second harmonic, $2{\rm Re}(e^{-2\lambda\tau}\zeta^2)$, in which one recognizes the steady and pulsating parts of the excess rain discussed in Section~\ref{Sec_profiles}. As the forward equation is linear in $Q$, each of these channels may be assigned a horizon of its own, $T_0$ for the former and $T_2$ for the latter, which leads to
\bea\label{Eq_WBF}
q(\theta)&=W^{T_0}_{11}(\theta)\,|z|^2+2\,{\rm Re}\bigl[W^{T_2}_{20}(\theta)\,z^2\bigr],\\
W^{T}_{jk}(\theta)&=F_{jk}\int_0^Te^{-m_{jk}s}G_0(s+\theta)\,ds,
\eea
where the rates $m_{jk}=j\lambda+k\bar\lambda$ and the rain strengths $F_{jk}$ are those of Eq.~\eqref{Eq_Fjk}, and the superscript $T$ recalls the memory over which the profile has been built. This formula gives to the profiles of Section~\ref{Sec_profiles} a constructive interpretation. Each past instant $t-s$ delivers a shower, of strength $F_{jk}$ at the present amplitude of the oscillation and weaker by a factor $e^{-m_{jk}s}$ at the time it fell, whose effect on the cloud at time $t+\theta$ is conveyed by $G_0(s+\theta)$. The profile $W^{T}_{jk}$ is the superposition of the showers received over a duration $T$, and the center manifold corresponds to a cloud that would remember all of them, as $W^{T}_{jk}$ tends to the profile $W_{jk}$ of Eq.~\eqref{Eq_W2CM} when $T\to\infty$.

The back-reaction on the critical oscillation follows from the application of $\Pi$ to $q$,
\bea\label{Eq_P}
\Pi(q)&=P_{11}|z|^2+P_{20}z^2+P_{02}\bar z^2,\\
P_{jk}&=\frac{F_{jk}}{\Delta'(\lambda)}\,\frac{1-e^{-(m_{jk}-\lambda)T_{jk}}}{m_{jk}-\lambda},
\eea
where $F_{02}=\overline{F_{20}}$, $T_{11}=T_0$ and $T_{20}=T_{02}=T_2$, and its subtraction from $q$ leaves the BF manifold. With $\boldsymbol T=(T_0,T_2)$ and $X=z\phi+\bar z\bar\phi$ in $H_{\mathfrak c}$, the latter reads
\be\label{Eq_Phi_explicit}
\boxed{
\begin{aligned}
\Phi_{\boldsymbol T}[X](\theta)&=W^{\mathfrak f}_{11}(\theta)\,|z|^2+2\,{\rm Re}\bigl[W^{\mathfrak f}_{20}(\theta)\,z^2\bigr],\\
W^{\mathfrak f}_{jk}(\theta)&=W^{T_{jk}}_{jk}(\theta)-P_{jk}\,\phi(\theta)-\overline{P_{kj}}\,\bar\phi(\theta)\\
&=F_{jk}\sum_{n}\frac{e^{\lambda_n\theta}}{\Delta'(\lambda_n)}\,\frac{1-e^{-(m_{jk}-\lambda_n)T_{jk}}}{m_{jk}-\lambda_n},
\end{aligned}}
\ee
where the sum runs over the damped roots $\lambda_n$ of $\Delta$, for $-\tau<\theta\le0$. The critical amplitude $z$ is then lifted to the history
\be\label{Eq_BF_lift}
u=\xi\phi+\bar\xi\bar\phi+\Phi_{\boldsymbol T}[z\phi+\bar z\bar\phi],
\ee
with $\xi$ given by Eqs.~\eqref{Eq_xi_z} and \eqref{Eq_P}.

\subsection{The cubic BF normal form and the origin of its memory}
The reduced equation is obtained in three steps, namely the projection of the transport problem onto the critical mode, the evaluation of the rain on the lifted history, and an average over the phase of the oscillation. For the first step, we apply $\Pi$ to $\dot u=\mathcal Au+\mathcal B(u)$. With $\xi=\Pi(u)$, the identity $\Pi(\mathcal Au)=\lambda\Pi(u)$ and Eq.~\eqref{Eq_Pi_source}, in which $c=-u(-\tau)^2/\mu$, lead to the exact relation
\be\label{Eq_xi_dot}
\dot\xi=\lambda\xi-\frac{u(-\tau)^2}{\mu\Delta'(\lambda)} .
\ee
The critical amplitude is thus coupled to the damped modes through a single number, the state $u(-\tau)=H(t-\tau)$ of the cloud from which the rain falling at time $t$ was formed.

For the second step, this state is evaluated on the lift \eqref{Eq_BF_lift}, which, by Eqs.~\eqref{Eq_q_split} and \eqref{Eq_xi_z}, is nothing but $u=z\phi+\bar z\bar\phi+q$. With $q(-\tau)$ given by Eq.~\eqref{Eq_WBF}, this yields
\bea\label{Eq_u_tau}
u(-\tau)=\;&e^{-\lambda\tau}z+e^{-\bar\lambda\tau}\bar z+W^{T_0}_{11}(-\tau)|z|^2\\
&+W^{T_2}_{20}(-\tau)z^2+\overline{W^{T_2}_{20}(-\tau)}\,\bar z^2 .
\eea
In the square of this expression, the monomial $z|z|^2$ arises in two ways only, either from the product of $e^{-\lambda\tau}z$ with the mean deficit, or from that of $e^{-\bar\lambda\tau}\bar z$ with the ripple, each of which is counted twice. Its coefficient is therefore
\be\label{Eq_u2_coeff}
2\bigl[e^{-\lambda\tau}W^{T_0}_{11}(-\tau)+e^{-\bar\lambda\tau}W^{T_2}_{20}(-\tau)\bigr].
\ee

For the last step, we return from $\xi$ to $z$ by means of Eq.~\eqref{Eq_xi_z}, $\xi=z+\Pi(q)$. According to Eq.~\eqref{Eq_P}, the quadratic terms $P_{jk}z^j\bar z^k$ of $\Pi(q)$ contribute $(m_{jk}-\lambda)P_{jk}z^j\bar z^k$ to $\dot\xi-\lambda\xi$, and they compensate the quadratic part of the rain, $F_{jk}/\Delta'(\lambda)$, up to a remainder due to the finite memory. Up to cubic terms, Eq.~\eqref{Eq_xi_dot} thus becomes
\bea\label{Eq_z_full}
\dot z&=\lambda z+\mathcal K(T_0,T_2)|z|^2z+\mathcal R_{\boldsymbol T}(z)+\cdots,\\
\mathcal R_{\boldsymbol T}(z)&=\sum_{j+k=2}\frac{F_{jk}}{\Delta'(\lambda)}\,e^{-(m_{jk}-\lambda)T_{jk}}\,z^j\bar z^k,
\eea
where the dots stand for the other cubic monomials and for terms of higher degree. In the frame that rotates with the oscillation, the monomials of $\mathcal R_{\boldsymbol T}$ vary as $e^{i\vartheta}$, $e^{-i\vartheta}$ and $e^{-3i\vartheta}$ with the phase $\vartheta$ of $z$, whereas $z$ and $|z|^2z$ are stationary. Averaging over $\vartheta$ retains the latter only, and leads to the cubic BF normal form
\bea\label{Eq_K}
\dot z&=\lambda z+\mathcal K(T_0,T_2)|z|^2z,\\
\mathcal K(T_0,T_2)&=-\frac{2}{\mu\Delta'(\lambda)}\Bigl[e^{-\lambda\tau}W^{T_0}_{11}(-\tau)\\
&\hspace{5.2em}+e^{-\bar\lambda\tau}W^{T_2}_{20}(-\tau)\Bigr],
\eea
whose coefficient has the structure of $g_1$ in Eq.~\eqref{Eq_g1}, with the profiles of infinite memory replaced by those of memory $T_0$ and $T_2$. The slaved response enters this coefficient through the state of the cloud that the rain reads, one delay earlier, and the horizons thus act as two dials on the feedback of rain upon the critical oscillation. In the limit of infinite horizons, the profiles \eqref{Eq_W2CM} are recovered, the remainder $\mathcal R_{\boldsymbol T}$ vanishes, and $\mathcal K$ reduces to the coefficient $\mathcal K(\infty)=g_1$ of the Stuart--Landau equation.

The average is the step at which memory enters the reduced dynamics. If the remainder $\mathcal R_{\boldsymbol T}$ were eliminated by a further change of variables, instead of being averaged, the coefficient $g_1$ would be recovered whatever the horizons, since the cubic coefficient of the normal form does not depend on the path by which it is computed. A finite memory is therefore a closure rather than another way of expanding the center manifold. It leaves in $\mathcal K$ two degrees of freedom, which are available to represent the effect of the interactions of higher order, and which attractor matching will determine.

Equations \eqref{Eq_P} and \eqref{Eq_Phi_explicit} reveal how unequally the modes contribute to this memory. The damped modes forget a shower within about one delay, as the horizon enters $\Phi_{\boldsymbol T}$ through the factors $e^{-(m_{jk}-\lambda_n)T}$, whose decay is set by the spectral gap. In the back-reaction $\Pi(q)$, by contrast, the corresponding factors decay at the rate ${\rm Re}\,\lambda$ only, and a shower keeps resonating within the critical oscillation for many periods. Figure~\ref{Fig_profiles}(c) makes this resonance visible: as the horizon increases, the mean deficit read by the rain does not settle monotonically to its center-manifold value but swings around it at the frequency of the critical mode, with an amplitude that decays over several tens of time units. Near the onset, the reservoir of memory is therefore the critical mode itself, which retains the imprint of the rain it has triggered.

\subsection{Attractor matching and state-dependent memory}\label{Sec_match}
It remains to determine how much of this memory is to be retained, and whether the same amount is suited to small and to large oscillations. The information required is supplied by the quintic CM normal form \eqref{Eq_g5}, whose limit cycle has a squared amplitude $s_5$ and a frequency $\Omega_5$ given by
\bea\label{Eq_s5}
s_5&=\frac{2\,{\rm Re}\,g^{(5)}_0}{-{\rm Re}\,g^{(5)}_1+\sqrt{({\rm Re}\,g^{(5)}_1)^2-4\,{\rm Re}\,g^{(5)}_0\,{\rm Re}\,g^{(5)}_2}},\\
\Omega_5&={\rm Im}\,g^{(5)}(s_5),
\eea
the former being the smallest positive root of ${\rm Re}\,g^{(5)}$. The memory carried by the cubic coefficient is in turn measured by the deviations of the two profiles from their center-manifold values,
\bea\label{Eq_ry}
r(T)&=W^{T}_{11}(-\tau)-W_{11}(-\tau),\\
y(T)&=W^{T}_{20}(-\tau)-W_{20}(-\tau),
\eea
of which $r$ is real, as it concerns the mean deficit, while $y$ is complex, as it concerns the ripple. By comparison of Eqs.~\eqref{Eq_g1} and \eqref{Eq_K}, one has
\bea\label{Eq_K_mem}
\mathcal K(T_0,T_2)&=\mathcal K(\infty)+p_0\bigl[r(T_0)+e^{2i\tau{\rm Im}\lambda}\,y(T_2)\bigr],\\
p_0&=-\frac{2e^{-\lambda\tau}}{\mu\Delta'(\lambda)} .
\eea

\begin{thm}[Attractor matching]\label{Thm_match}
Assume that the Hopf bifurcation at $\tau_c$ is supercritical, that is ${\rm Re}\,g_1<0$ at $\tau=\tau_c$, and let $\tau>\tau_c$ be sufficiently close to $\tau_c$.

\noindent{\rm (i) Matched coefficient.} The cubic BF normal form Eq.~\eqref{Eq_K} matches the limit cycle of the quintic CM normal form, in amplitude and in frequency,  if and only if
\be\label{Eq_match}
\mathcal K(T_0,T_2)=\mathcal K_*:=\frac{i\,\Omega_5-\lambda}{s_5}.
\ee
This cycle is then unique, and it attracts every solution but the steady state.

\noindent{\rm (ii) Memory horizons.} There is a constant $c>0$, independent of $\tau$, such that any coefficient $\mathcal K$ with $|\mathcal K-\mathcal K(\infty)|\le c$ is of the form $\mathcal K(T_0,T_2)$ for some finite horizons. With $\rho=[\mathcal K-\mathcal K(\infty)]/p_0$, these horizons are the solutions of the two scalar equations
\bea\label{Eq_T_select}
{\rm Im}\bigl[e^{2i\tau{\rm Im}\lambda}\,y(T_2)\bigr]&={\rm Im}\,\rho,\\
r(T_0)&={\rm Re}\bigl[\rho-e^{2i\tau{\rm Im}\lambda}\,y(T_2)\bigr],
\eea
solved one after the other. In particular, Eq.~\eqref{Eq_match} admits solutions, since $\mathcal K_*-\mathcal K(\infty)=O(\eta)$.

\noindent{\rm (iii) State dependence.} Among the coefficients that are affine in $s=|z|^2$, there is a unique one that equals $\mathcal K(\infty)$ at the steady state and $\mathcal K_*$ on the cycle, which leads to
\bea\label{Eq_sd}
\dot z&=\bigl[\lambda+\mathcal K_{\rm BF}(s)\,s\bigr]z,\\
\mathcal K_{\rm BF}(s)&=\mathcal K(\infty)+\bigl[\mathcal K_*-\mathcal K(\infty)\bigr]\frac{s}{s_5}.
\eea
For each $s$ in $[0,s_5]$, there are finite horizons $T_0(s)$ and $T_2(s)$ for which $\mathcal K_{\rm BF}(s)=\mathcal K(T_0(s),T_2(s))$. Up to the cycle, Eq.~\eqref{Eq_sd} is thus the BF normal form derived from the BF system \eqref{Eq_BF_DDE}, when its horizons depend on the amplitude $|z|$ of the state observed. Moreover, Eq.~\eqref{Eq_sd} matches the limit cycle of the quintic CM normal form, and it agrees with the latter at every amplitude up to the cycle,
\be\label{Eq_sd_bound}
\sup_{0\le s\le s_5}\bigl|\lambda+\mathcal K_{\rm BF}(s)s-g^{(5)}(s)\bigr|=O(\eta^3),
\ee
which is the order of the terms neglected by the quintic CM normal form itself.
\end{thm}

\begin{proof}
{\rm (i)} Along the solutions of Eq.~\eqref{Eq_K}, the squared amplitude obeys $\dot s=2s({\rm Re}\,\lambda+s\,{\rm Re}\,\mathcal K)$, while the phase rotates at the rate ${\rm Im}\,\lambda+s\,{\rm Im}\,\mathcal K$. A cycle of squared amplitude $s_5$ and frequency $\Omega_5$ thus exists if and only if $\lambda+\mathcal Ks_5=i\Omega_5$, which is Eq.~\eqref{Eq_match}. Since ${\rm Re}\,\lambda>0$, one then has ${\rm Re}\,\mathcal K_*=-{\rm Re}\,\lambda/s_5<0$, so that $\dot s$ is positive for $0<s<s_5$ and negative for $s>s_5$.

{\rm (ii)} The fundamental solution admits the expansion $G_0(t)=\sum_\ell e^{\ell t}/\Delta'(\ell)$ for $t>0$, where the sum runs over all the roots of $\Delta$. Inserted into Eq.~\eqref{Eq_WBF}, it gives for $T>\tau$
\be\label{Eq_tail}
W^{T}_{jk}(-\tau)-W_{jk}(-\tau)=-F_{jk}\sum_\ell\frac{e^{-\ell\tau}}{\Delta'(\ell)}\,\frac{e^{-(m_{jk}-\ell)T}}{m_{jk}-\ell}.
\ee
Since $m_{11}-\lambda=\bar\lambda$, $m_{20}-\lambda=\lambda$ and $m_{20}-\bar\lambda=2\lambda-\bar\lambda$, the critical pair contributes
\bea\label{Eq_ry_crit}
r(T)&=-2F_{11}\,{\rm Re}\Bigl[\frac{e^{-\lambda\tau}}{\bar\lambda\Delta'(\lambda)}\,e^{-\bar\lambda T}\Bigr]+\cdots,\\
y(T)&=-F_{20}\Bigl[\frac{e^{-\lambda\tau}}{\lambda\Delta'(\lambda)}\,e^{-\lambda T}\\
&\qquad\quad+\frac{e^{-\bar\lambda\tau}}{(2\lambda-\bar\lambda)\,\overline{\Delta'(\lambda)}}\,e^{-(2\lambda-\bar\lambda)T}\Bigr]+\cdots,
\eea
where the dots stand for the damped modes, whose contribution decays exponentially at a rate that remains bounded away from zero as $\tau\to\tau_c$. Equations~\eqref{Eq_T_select} are obtained from Eq.~\eqref{Eq_K_mem}, divided by $p_0$, by separating the imaginary part, to which the real number $r(T_0)$ does not contribute, from the real one. To solve the first of them, we set $T=\ln(1/\delta)/{\rm Re}\,\lambda+t$, with $\delta$ in $(0,1)$ fixed and $t$ varying over one period $2\pi/{\rm Im}\,\lambda$. In the limit $\tau\to\tau_c$, the two terms of $y$ have moduli $a_2\delta$ and $a_2\delta/3$, for some $a_2>0$, since $|2\lambda-\bar\lambda|/|\lambda|\to3$, and they rotate at the frequencies ${\rm Im}\,\lambda$ and $3\,{\rm Im}\,\lambda$. When the first term, multiplied by $e^{2i\tau{\rm Im}\lambda}$, is aligned with $i$ or with $-i$, the second cannot reverse the sign of the imaginary part, and the latter covers therefore the interval $[-a_2\delta/2,a_2\delta/2]$ within a period. A horizon $T_2$ exists by continuity as soon as $|\rho|\le a_2\delta/2$, and the right-hand side of the second equation is then bounded by $2a_2\delta$. As $T_0$ varies over one period following $1/{\rm Re}\,\lambda$, the oscillation of $r$ has an amplitude close to $a_0/e$, for some $a_0>0$, and it covers this range provided that $\delta$ has been chosen small enough with respect to $a_0/a_2$. This choice does not depend on $\tau$, whence the constant $c$. Lastly, ${\rm Re}\,\lambda$ and $s_5$ are of order $\eta$, and by Eq.~\eqref{Eq_g5}, $\lambda-g^{(5)}_0=O(\eta^3)$ and $g_1-g_1^{(5)}=O(\eta^2)$. The relation $g^{(5)}(s_5)=i\Omega_5$ thus gives
\be\label{Eq_dK}
\mathcal K_*-\mathcal K(\infty)=g^{(5)}_2s_5+\frac{g_0^{(5)}-\lambda}{s_5}+g_1^{(5)}-g_1=O(\eta).
\ee

{\rm (iii)} The first assertion is immediate. The existence of the horizons follows from (ii), as $|\mathcal K_{\rm BF}(s)-\mathcal K(\infty)|\le|\mathcal K_*-\mathcal K(\infty)|=O(\eta)$ on $[0,s_5]$. In the BF system \eqref{Eq_BF_DDE}, the state $z$ is fixed, and so are the horizons $T_0(|z|^2)$ and $T_2(|z|^2)$. The solution \eqref{Eq_WBF} is therefore unchanged, and the steps leading to Eq.~\eqref{Eq_K} apply. The time derivative of $\Pi(q)$ in Eq.~\eqref{Eq_xi_z} receives an additional contribution from the variation of the horizons with $|z|^2$, but the latter only multiplies the monomials $z^2$, $|z|^2$ and $\bar z^2$ by functions of $|z|^2$. It is removed by the average over the phase, as $\mathcal R_{\boldsymbol T}$ is. The difference between the two laws is a polynomial of degree two in $s$, which takes the value $\lambda-g_0^{(5)}$ at $s=0$, where its derivative is $g_1-g_1^{(5)}$, and which vanishes at $s=s_5$ by construction. It is thus equal to
\be\label{Eq_d}
\Bigl(1-\frac s{s_5}\Bigr)\Bigl[\bigl(\lambda-g_0^{(5)}\bigr)\Bigl(1+\frac s{s_5}\Bigr)+\bigl(g_1-g_1^{(5)}\bigr)s\Bigr],
\ee
and Eq.~\eqref{Eq_sd_bound} follows from the estimates above. In particular, both laws vanish in real part at $s_5$ with the same frequency, and they have there the same slope up to $O(\eta^2)$, so that the cycle is attracting for Eq.~\eqref{Eq_sd} as it is for the quintic CM normal form.
\end{proof}

The first part of the theorem expresses that, on a cycle, a memory and a term of higher order cannot be told apart. The oscillation settles where the growth of the critical mode is balanced by its depletion through rain, and once the squared amplitude is fixed at $s_5$, the quintic term acts as a correction of the cubic coefficient, equal to $g^{(5)}_2s_5$ at leading order in Eq.~\eqref{Eq_dK}. Attractor matching asks the finite memory of the cloud to provide this correction. The second part tells that it can, and assigns a role to each channel. The mean deficit is real, and it thus moves $\mathcal K$ along a fixed direction of the complex plane, that of $p_0$, on which depletion and rotation vary in a fixed proportion. The ripple has a phase, by which it reaches the transverse direction. The horizon $T_2$ is therefore set first, by the balance between depletion and rotation that the mean deficit cannot adjust, and the horizon $T_0$ supplies the depletion that is still missing. In both cases, the resonance of the critical mode with the rain it has triggered is what allows for reaching the target, since the memory of the damped modes fades too rapidly to contribute.

For the cloud--rain delay equation, Eq.~\eqref{Eq_g1} gives ${\rm Re}\,g_1=-4.79$ at $\tau=\tau_c$, and the bifurcation is indeed supercritical. At $\tau=0.85$, the coefficients \eqref{Eq_g5} take the values $g^{(5)}_0=0.0841+2.3553\,i$, $g^{(5)}_1=-(3.38+1.68\,i)$ and $g^{(5)}_2=-(57.1+37.2\,i)$, from which Eq.~\eqref{Eq_s5} gives $s_5=0.0188$ and $\Omega_5=2.310$. With the critical root $\lambda=0.0844+2.3556\,i$, the matched coefficient \eqref{Eq_match} is $\mathcal K_*=-(4.48+2.39\,i)$, larger than that of the Stuart--Landau equation by about one third, and Eqs.~\eqref{Eq_T_select} are solved by $T_0=7.02$ and $T_2=6.40$, that is between two and three periods of the oscillation. As $r$ and $y$ oscillate with the horizon, other solutions exist, which all lead to the same reduced equation; the one retained is that for which the second-order lift \eqref{Eq_BF_lift} is the closest to the cycle of the quintic CM normal form. In Fig.~\ref{Fig_profiles}(c), it lies near a minimum of the curve, where the deficit read by the rain is markedly deeper than its center-manifold value. An infinite memory averages out the resonant response of the cloud, and thereby underestimates the mean thinning by which rain limits the oscillation, while a finite memory retains it and restores the saturation missed by the Stuart--Landau equation.

The last part of the theorem indicates where this memory should depend on the state. The matching condition concerns the cycle, whereas small oscillations trigger too little rain for the interactions of higher order to matter, and they obey the center-manifold coefficient. The state dependence interpolates between these two regimes. It is not a correction added to the BF normal form from outside, for it is produced by the BF system itself once its horizons depend on the state. With one forward variable for each channel, this system reads
\bea\label{Eq_BF_sdT}
\frac{d\zeta}{ds}&=\lambda\zeta,\qquad \zeta(t)=z,\\
\frac{dQ_0}{ds}&=-Q_0-\alpha Q_0(s-\tau)+F_{11}|\zeta(s)|^2,\\
\frac{dQ_2}{ds}&=-Q_2-\alpha Q_2(s-\tau)+2\,{\rm Re}\bigl[F_{20}\,\zeta(s)^2\bigr],\\
Q_j(s)&=0\ \ \text{for}\ s\le t-T_j(|z|^2),\qquad j=0,2,
\eea
with $Q=Q_0+Q_2$. The equations are those of Eq.~\eqref{Eq_BF_DDE}, and only the instant from which the showers are remembered now depends on the strength of the oscillation observed at time $t$. As this strength is a given of the BF system, its solution is still Eq.~\eqref{Eq_WBF}, and the resulting coefficient is $\mathcal K(T_0(|z|^2),T_2(|z|^2))$. When the horizons solve Eqs.~\eqref{Eq_T_select} for $\mathcal K=\mathcal K_{\rm BF}(|z|^2)$, this coefficient is exactly that of Eq.~\eqref{Eq_sd}, at every amplitude from the steady state up to the cycle. At $\tau=0.85$, these horizons are obtained by continuation from the cycle toward the steady state, and they vary smoothly from $(T_0,T_2)=(7.02,6.40)$ to $(6.67,6.27)$, where the memory contributions of the two channels compensate each other and the center-manifold coefficient is recovered. A slight lengthening of the memory as the oscillation strengthens is thus all that is needed for the rain to limit it at the right amplitude.

The same coefficient can be obtained by keeping the horizons fixed at their values $T_0$ and $T_2$ on the cycle, and by letting the older showers fade instead of discarding them. In this version of the BF system, the forward equations are integrated from the infinite past, that is with $T_j=\infty$ in the last line of
Eq.~\eqref{Eq_BF_sdT}, and the rain of the channel $j$, that is
$F_{11}|\zeta(s)|^2$ or $2{\rm Re}[F_{20}\zeta(s)^2]$, is multiplied by the
weight
\be\label{Eq_fading}
w_j(s)=\begin{cases}1, & t-T_j<s\le t,\\[2pt] 1-|z|^2/s_5, & s\le t-T_j.\end{cases}
\ee

As the forward equations are linear in the rain, their solution is the combination, with the weights $1-|z|^2/s_5$ and $|z|^2/s_5$, of the solutions with infinite and with finite memory. The same holds for the cubic coefficient, which is linear in the profiles, and thus
\be\label{Eq_fading_K}
\Bigl(1-\frac{|z|^2}{s_5}\Bigr)\mathcal K(\infty)+\frac{|z|^2}{s_5}\,\mathcal K(T_0,T_2)=\mathcal K_{\rm BF}(|z|^2),
\ee
since $\mathcal K(T_0,T_2)=\mathcal K_*$. The affine dependence on $|z|^2$ assumed in Theorem~\ref{Thm_match} acquires in this way a simple meaning. A weak oscillation keeps the memory of all its past showers, as in the center manifold, and it forgets the oldest ones in proportion to its squared amplitude, until only those of the last $T_0$ and $T_2$ units of time are remembered on the cycle. The slight lengthening of the horizons in Eq.~\eqref{Eq_BF_sdT} and the fading of the older showers in Eq.~\eqref{Eq_fading} are thus two representations of one and the same feedback of rain on the critical oscillation, as both lead to the coefficient $\mathcal K_{\rm BF}(|z|^2)$.

It is worth specifying the degree in $z$ of the equations at stake. The BF normal form \eqref{Eq_K} of parts (i) and (ii) is cubic. That of part (iii), Eq.~\eqref{Eq_sd}, is cubic with an amplitude-dependent coefficient, and once this dependence is written out, it becomes
\be\label{Eq_sd_exp}
\dot z=\lambda z+\mathcal K(\infty)\,z|z|^2+\frac{\mathcal K_*-\mathcal K(\infty)}{s_5}\,z|z|^4,
\ee
that is a polynomial of degree five. The last monomial does not result from a computation of the interactions at fifth order. What matters here is the BF system \eqref{Eq_BF_DDE} from which both equations originate, and which may be viewed as their mother system. Its backward equation is linear, and its forward equation retains only the rain triggered by the critical mode. For an infinite horizon, this system provides the leading-order approximation of the center manifold, and thereby the coefficient $\mathcal K(\infty)=g_1$, which describes the saturation of the oscillation close to criticality. Away from criticality, no interaction is added to the mother system, but its memory is adjusted, as in Eq.~\eqref{Eq_BF_sdT}. A finite horizon modifies the value of the cubic coefficient, and the dependence of this horizon on the amplitude generates in turn the term $z|z|^4$. The information of higher order enters only through the limit cycle on which the memory is matched, that is through $s_5$ and $\Omega_5$.

The benefit of this dependence is felt in the way the oscillation recovers from a perturbation. With a constant coefficient $\mathcal K_*$, the cycle has the right amplitude, but a perturbation of $s$ relaxes at the rate $2s_5{\rm Re}\,\mathcal K_*=-2\,{\rm Re}\,\lambda$, imposed by the linear growth alone, as for the Stuart--Landau equation. With the coefficient $\mathcal K_{\rm BF}(s)$, this rate becomes
\be\label{Eq_relax}
-2\,{\rm Re}\,\lambda+2s_5\,{\rm Re}\bigl[\mathcal K_*-\mathcal K(\infty)\bigr],
\ee
and the recovery is accelerated because a cloud displaced outward produces more rain and experiences, at the same time, a larger memory correction. The resulting contraction over one period passes from $0.63$ to $0.57$, to be compared with $0.52$ for the delay equation (Table~\ref{Tab_det}). According to Eq.~\eqref{Eq_sd_bound}, the memory correction plays the role of a quintic term at every amplitude, and not only on the cycle, with the coefficient $[\mathcal K_*-\mathcal K(\infty)]/s_5=-(55.7+35.1\,i)$ close to $g_2^{(5)}$. Finite memory may in this sense be traded for higher order.

The history of the cloud is obtained from $z$ through the CM lift of fourth order, given by Eq.~\eqref{Eq_A_lift} with $\nu=0$, and Eq.~\eqref{Eq_sd}, together with this lift, constitutes the BF normal form in the absence of forcing. Its extension to jumps and noise, which rests on the same construction, is the object of Section~\ref{Sec_BF_noise}. The distance to the onset $\eta$ does not play the same role in this normal form as in the CM ones. The coefficients $\lambda$ and $\mathcal K(\infty)=g_1$ of Eq.~\eqref{Eq_sd} are computed at the actual delay by means of Eqs.~\eqref{Eq_char} and \eqref{Eq_g1}, and they are not expanded in $\eta$. The latter intervenes in two places only, first in the matched coefficient $\mathcal K_*$, through the amplitude $s_5$ and the frequency $\Omega_5$ of the cycle of Eq.~\eqref{Eq_quintic}, and second in the lift, which contains the terms $\eta^iz^j\bar z^k$ with $2i+j+k\le4$. The memory thereby conveys to an equation written at the actual delay the information that the joint expansion in $z$ and $\eta$ has made accurate.

The limit cycle of the BF normal form is shown in Fig.~\ref{Fig_cycle}(e). It can hardly be distinguished from that of the delay equation, including in the flattened crest and in the elongated trough that the Stuart--Landau equation misses, nor from that of the quintic CM normal form, as expected from Theorem~\ref{Thm_match}. The memory of the rain has thus supplied, through the amplitude-dependent coefficient of a cubic normal form, what the center manifold provides at the next order only.

\subsection{Isochrons on the egg-shaped limit cycle}\label{Sec_isochrons}
Having the right limit cycle is a prerequisite for the study of kicks, although the outcome of a kick is decided away from the cycle. A kick displaces the cloud from its cycle, to which it returns with a phase that depends on where it was sent, and all the states that return with the same phase form an isochron. The isochrons thus divide the neighborhood of the cycle according to the future of the perturbations. When they are curved, two clouds displaced by different amounts in the same direction land on different isochrons, and come back to the cycle ahead of or behind one another. This is the shear from which chaos may emerge under repeated kicks \cite{wang2003strange,Young2016}, and a reduced equation is of use for this purpose only if it places the isochrons where the delay equation does.

For a normal form $\dot z=zg(|z|^2)$, whose amplitude evolves independently of
its phase, the isochrons are known in closed form
\cite{Winfree1974,winfree1980geometry}, as the level sets of the asymptotic
phase
\be\label{Eq_iso}
\Theta(z)=\arg z-\int_{|z_*|}^{|z|}\frac{{\rm Im}\,g(r^2)-\Omega}{r\,{\rm Re}\,g(r^2)}\,dr,
\ee
where $z_*$ and $\Omega$ are the critical amplitude and the frequency on the cycle. For a cubic normal form with a constant coefficient, they are logarithmic spirals that turn by ${\rm Im}\,g_1/{\rm Re}\,g_1$ radians each time the amplitude is multiplied by $e$, as derived for the Hopf normal form in \cite{Tantet_al_Hopf}. This number, the twist, measures the shear experienced by neighboring states that rotate at different amplitudes. For the BF normal form, Eq.~\eqref{Eq_iso} applies with $g(s)=\lambda+\mathcal K_{\rm BF}(s)s$, according to Eq.~\eqref{Eq_sd}. In all cases, the spirals are carried from the variable $z$ to the plane $(H(t-\tau),H(t))$ by the lift, which gives them their actual shape around the egg-shaped cycle. 
In the language of the Koopman operator \cite{budivsic2012applied}, $e^{i\Theta}$ is, up to a constant
factor, the eigenfunction associated with the Koopman eigenvalue $i\Omega$
\cite[Prop.~1 and Remark 2]{Mauroy2012}. For the Stuart--Landau equation, this eigenfunction was
written in closed form in \cite[Eqs.~(4.13)--(4.14)]{bagheri2013koopman}, in the analysis of the
cylinder wake, together with those that describe the decay of the amplitude
toward the cycle. The addition of a weak noise damps the corresponding (Ruelle-Pollicott)
eigenvalues, which then lie on a parabola
\cite{bagheri2014effects,Tantet_al_Hopf}, while the isochrons remain the
lines of constant phase of the eigenfunctions of the Kolmogorov operator, the
stochastic counterpart of the Koopman operator \cite{Tantet_al_Hopf}, and they
were found to organize in the same way the phase of the Kolmogorov modes of the 
El Ni\~no recharge oscillator model \cite{Jin1997} subject to noise \cite{chekroun2025kolmogorov}.

Returning to
the unforced dynamics, the asymptotic phase $\Theta$ and such an amplitude
provide an action--angle representation of the flow in the basin of the
cycle, of the kind introduced for stable steady states in
\cite{mauroy2013isostables}. Once transported by the lift, the BF normal form
thus supplies an explicit approximation of the Koopman eigenfunction
$e^{i\Theta}$ of the delay equation, on the histories slaved to the critical
mode.

\begin{figure*}[t]
\centering\includegraphics[width=\textwidth]{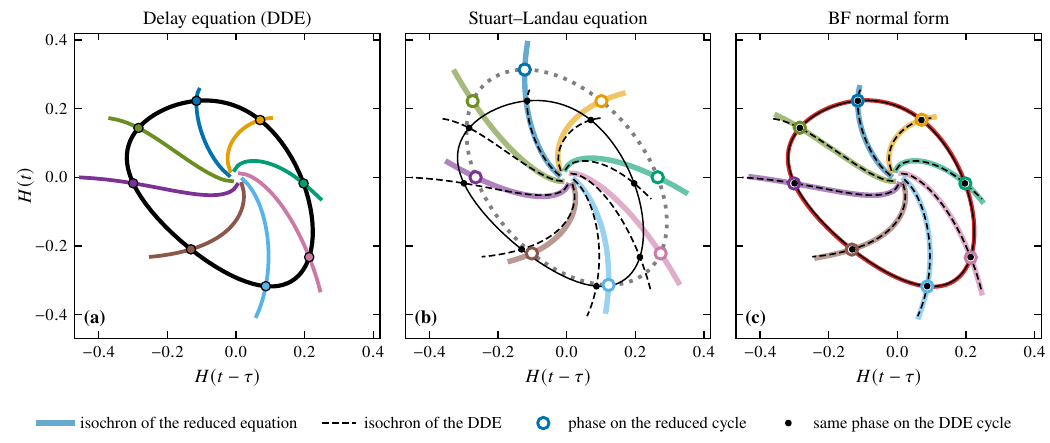}
\caption{{\bf The BF normal form places the isochrons where the delay equation does, which the Stuart--Landau equation fails to do.} Limit cycle and isochrons at $\tau=0.85$, in the plane $(H(t-\tau),H(t))$. Each colored curve gathers the states that reach the cycle with the same asymptotic phase; the eight phases are equally spaced by one eighth of a period, and a color refers to the same phase in the three panels. {\bf Panel (a):} Delay equation, integrated until the cycle (black) is reached from the histories $W[z]$ of the CM lift \eqref{Eq_trunc_eta} at eleventh order. {\bf Panel (b):} Stuart--Landau equation \eqref{Eq_SL}, whose isochrons are the level sets of the phase \eqref{Eq_iso}, transported to this plane by its linear lift. The cycle (dotted) is too wide, and its isochrons depart from those of the delay equation (dashed) as the amplitude grows. {\bf Panel (c):} BF normal form \eqref{Eq_sd} resulting from Theorem~\ref{Thm_match}, whose isochrons are transported by the fourth-order lift \eqref{Eq_A_lift}. Its cycle (red) and its isochrons coincide with those of the delay equation inside the cycle, and remain close to them outside. In panels (b) and (c), open circles mark the eight phases on the reduced cycle, and black dots the same phases on the cycle of the delay equation (thin black line).}\label{Fig_iso}
\end{figure*}

For the delay equation, the isochrons live in the space of histories. To represent them in the same plane, we consider the histories $W[z]$ provided by the CM lift \eqref{Eq_trunc_eta} at eleventh order, for amplitudes that range from the vicinity of the steady state to $25\%$ beyond the cycle, and we integrate the delay equation from each of them until the cycle is reached, in the spirit of the forward integration of \cite{Mauroy2012}. The phase attained is that of the initial history, and the histories sharing a same phase draw the curves shown in Fig.~\ref{Fig_iso}(a).

These isochrons turn around the steady state as they approach the cycle, by about half a radian each time the amplitude is multiplied by $e$. The Stuart--Landau equation possesses nearly the same twist (Table~\ref{Tab_det}), and close to the steady state its isochrons are indeed those of the delay equation. The two families separate however as the amplitude grows (Fig.~\ref{Fig_iso}b), since the linear lift ignores the mean deficit and the ripple by which rain deforms the oscillation. The isochrons are then attached to the wrong places of a cycle that is itself too wide. A cloud located on the actual cycle is thereby assigned a phase that may be wrong by about one twentieth of a period, before any kick has been applied.

The BF normal form corrects both defects, as shown in Fig.~\ref{Fig_iso}(c). The memory selected by Theorem~\ref{Thm_match} sets the amplitude and the frequency of the cycle, and its dependence on the state, Eq.~\eqref{Eq_sd}, sets the twist of the isochrons away from it, whereas the lift places these isochrons with respect to the crest and the trough of the cloud. Their agreement with the isochrons of the delay equation holds from the vicinity of the steady state to the cycle, where the phase is recovered to within a hundredth of a radian or so, and it deteriorates only slowly beyond. The theorem requires the cycle to be the right one, and what is gained in practice is the geometry of the flow around it. It is this geometry that converts a kick into a phase shift, and that we now put to the test.

\section{Response to a kick}\label{Sec_iso}
The previous comparison concerns histories that follow the lift. A more demanding one consists of leaving the cycle by a kick. We perturb the cycle by multiplying the critical component of a history by a factor $1+\kappa_0$, and compare the phase that the delay equation eventually reaches with the prediction $\Theta(z)$, in which $z$ must be deduced from the kicked amplitude $\xi$. The two are related by $\xi=\chi(z)$, with $\chi(z)=\Pi(W[z])$ the critical amplitude of the history that the lift assigns to $z$, and this relation can be inverted as long as the determinant
\be\label{Eq_J}
J(z)=|\partial_z\chi|^2-|\partial_{\bar z}\chi|^2
\ee
remains positive. The outcome is shown in Fig.~\ref{Fig_cycle}(f), as a function of $\kappa_0$. For inward kicks, even those that bring the cloud close to its steady state, and for moderate outward ones, the BF normal form predicts the phase shift with the accuracy of the quintic CM normal form. The Stuart--Landau equation exhibits a different behavior, as its error grows steadily from inward to outward kicks and is already substantial in the absence of any kick. The latter observation is instructive, as it shows that a sizable part of the error does not originate from the isochrons but from the lift. Deprived of the mean deficit and of the ripple, the Stuart--Landau equation misreads the phase of the cloud on the cycle itself, and it would do so again at each kick of a long sequence. The prediction ceases to exist for large outward kicks. Close to the steady state, $\chi$ is nearly the identity and $J$ is close to $1$, but $J$ decreases near the crest of the oscillation as the amplitude grows, and it vanishes there for kicks slightly above $30\%$ for the BF normal form, and slightly below for the quintic CM normal form. On the curve $J=0$, the image of the plane by $\chi$ folds back onto itself: two neighboring values of $z$ on either side of this curve have the same critical amplitude $\xi$, and the values of $\xi$ located beyond the fold are not reached at all. The variable $z$ is then no longer a coordinate for the kicked history, which sets the range of amplitudes over which the reduction can be used.

\begin{table}[t]
\caption{Unforced dynamics at $\tau=0.85$. Errors of amplitude, area mismatch of the cycle, contraction per period, twist of the isochrons (rad per factor $e$ in amplitude), largest phase gap along an isochron, and rms phase error after kicks of $-80\%$ and $+20\%$ (rad). SL: Stuart--Landau. Cubic and quintic: CM normal forms.}\label{Tab_det}
\begin{ruledtabular}
\begin{tabular}{lccccc}
 & DDE & SL & Cubic & Quintic & BF\\\hline
Amplitude (\%) & --- & 14.4 & 0.62 & 0.10 & 0.10\\
Area (\%) & --- & 38 & 2.0 & 0.26 & 0.83\\
Contraction & 0.524 & 0.632 & 0.647 & 0.567 & 0.568\\
Twist & 0.536 & 0.505 & 0.552 & 0.539 & 0.540\\
Isochron gap & --- & 0.062 & 0.033 & 0.007 & 0.008\\
Kick $-80\%$ & --- & 0.039 & 0.026 & 0.008 & 0.008\\
Kick $+20\%$ & --- & 0.129 & 0.011 & 0.007 & 0.007
\end{tabular}
\end{ruledtabular}
\end{table}

\section{Intermittent rain and turbulence as a stochastic forcing}\label{Sec_jump}
\subsection{Jump process and stochastic transport problem}
The delay equation \eqref{Eq_DDE} treats rain as a continuous process, whereas rain is known to be intermittent, and it ignores the turbulent fluctuations experienced by the cloud. Following \cite{Chekroun_al22SciAdv}, we account for these two missing ingredients by forcing the critical mode with
\be\label{Eq_G}
F(t,\xi)=iD\,f(t)\,\xi|\xi|^2+\sigma\dot W(t),
\ee
where $\dot W$ is a real white noise, $D$ and $\sigma$ are nonnegative parameters, and $f$ is a random square signal. Given a firing rate $f_r$ in $(0,1)$ and a duration $\Delta t>0$, the latter is the jump process defined by
\be\label{Eq_f}
f(t)=\mathds 1_{\{U_n\le f_r\}},\qquad n\Delta t\le t<(n+1)\Delta t,
\ee
where the $U_n$ are independent random variables, uniformly distributed over $[0,1]$. At the beginning of each time slot, the forcing is thus switched on with probability $f_r$, or off with probability $1-f_r$, independently of the past, so that $f$ alternates between active and quiet episodes of random duration, lasting $\Delta t/(1-f_r)$ and $\Delta t/f_r$ on average. On-off triggers of this type have been advocated in conceptual models of precipitation \cite{stechmann2011stochastic}, and stochastic jump processes in the parameterization of tropical convection \cite{majda2008stochastic}.

Each term of Eq.~\eqref{Eq_G} has a definite geometric role. In the normal form, the coefficient of $z|z|^2$ carries the feedback of rain on the critical oscillation, and the term $iDf(t)\xi|\xi|^2$ intermittently modifies its imaginary part, on which the twist of the isochrons depends. Whenever the forcing is active, a state rotates at a rate enhanced by $D|\xi|^2$, which is larger for deeper oscillations, and two states of different amplitudes are thereby driven apart in phase. The white noise acts along the real direction and disperses the amplitudes, thus providing the differences on which this shear operates. Stretching is in this way ensured by the jumps, and folding by the interplay of the noise with the nonlinear relaxation toward the cycle.

The forcing is lifted to the space of histories through the critical and conjugate modes \eqref{Eq_phi}, which leads to the stochastic transport problem \cite{Chekroun_al22SciAdv}
\bea\label{Eq_SPDE}
\partial_tu&=\partial_\theta u+F\bigl(t,\Pi(u)\bigr)\phi+\overline{F\bigl(t,\Pi(u)\bigr)}\,\bar\phi,\\
\partial_\theta u|_{\theta=0}&=-u(t,0)-\alpha u(t,-\tau)-\tfrac1\mu u^2(t,-\tau),
\eea
with $\Pi$ defined in Eq.~\eqref{Eq_proj}. 
A kick is therefore not a force added to the right-hand side of the delay equation. It acts on the entire history of the cloud, which it displaces along the trace \eqref{Eq_phi_real} of a critical oscillation, before the nonlinear boundary condition transmits its effect to the damped modes. The stochastic response of the cloud is then given by $H(t)=u(t,0)$.

As in \cite{Chekroun_al22SciAdv}, we take $f_r=0.7$ and $\Delta t=10^{-2}$. The strengths used therein at $\tau=1$, $D=60$ and $\sigma=0.1$, are transposed to the present delay by preserving the ratios $D|z_*|^2/{\rm Re}\,\lambda$ and $\sigma^2/({\rm Re}\,\lambda\,|z_*|^2)$, which compare the shear and the noise with the relaxation toward the cycle. This gives $D=92.8$ and $\sigma=0.043$. A single slot then rotates the oscillation by a few hundredths of a radian typically, and the forcing owes its strength to the few hundred slots that follow one another within a period.

\subsection{From many kicks to a mean rotation}
This separation between the duration of a slot and the period of the oscillation has an important consequence for the reduction. The kicks act first through their accumulation, that is through their mean, and with $\kappa=Df_r$, this mean amounts to a rotation of the critical mode at the rate
\be\label{Eq_nu}
\nu=\kappa|z|^2,
\ee
which turns out to be as large as the natural frequency of the oscillation. A normal form derived around the unforced cycle cannot absorb such a rotation as a perturbation, and it must be incorporated at the outset. We therefore decompose the action of the jumps into
\bea\label{Eq_split}
Df(t)\,\xi|\xi|^2=\;&\kappa|z|^2\xi+\kappa\bigl(|\xi|^2-|z|^2\bigr)\xi\\
&+D\bigl(f(t)-f_r\bigr)\xi|\xi|^2 .
\eea
The first term is included in the linear operator, where it shifts the critical eigenvalue to $\lambda_\nu=\lambda+i\nu$ while leaving the critical and damped modes unchanged. The second, which stems from the distinction between the amplitude of the normal form and that of the history, is expanded together with the rain. Only the third, of zero mean, remains as a genuine random forcing of the reduced equation.

The construction of Section~\ref{Sec_BF} carries over to the shifted operator, as detailed in Appendix~\ref{App_drift}, and leads to the BF normal form
\be\label{Eq_final}
\dot z=\bigl[\lambda+i\kappa s+\mathcal K_{\rm BF}(s)\,s\bigr]z,\qquad s=|z|^2,
\ee
with the state-dependent coefficient
\be\label{Eq_KBF}
\mathcal K_{\rm BF}(s)=\mathcal K(\infty;\kappa s)+\bigl[\mathcal K_*-\mathcal K(\infty;\nu_*)\bigr]\frac{s}{s_5},\qquad \nu_*=\kappa s_5.
\ee
This coefficient has the form given by part (iii) of Theorem~\ref{Thm_match}, Eq.~\eqref{Eq_sd}, with three differences that all stem from the rotation. The center-manifold coefficient $\mathcal K(\infty)=g_1$ becomes a function $\mathcal K(\infty;\nu)$ of the rotation rate, given by Eq.~\eqref{Eq_A_K} for infinite horizons, and it is evaluated at the rate $\nu=\kappa s$ corresponding to the amplitude considered. The quantities $s_5$ and $\Omega_5$ are the squared amplitude and the frequency of the limit cycle that the quintic CM normal form possesses in the presence of the mean rotation, and $\nu_*$ is the rotation rate on this cycle. The matched value $\mathcal K_*$ is finally computed anew from this cycle. When $D=0$, the mean rotation vanishes, $\mathcal K(\infty;0)=g_1$, and Eqs.~\eqref{Eq_final} and \eqref{Eq_KBF} reduce to Eq.~\eqref{Eq_sd}. Equation~\eqref{Eq_final} is the deterministic part of the BF normal form in all the results with jumps presented below.

The mean rotation does more than accelerate the oscillation, for the rain responds one delay later to a cloud that now oscillates much faster, and the balance between growth and depletion is shifted accordingly. As $D$ is increased toward its nominal value, the averaged delay equation leaves a branch of slow cycles and settles on a faster and wider one, whose frequency is more than twice that of the unforced oscillation. The quintic CM normal form, once it includes the mean rotation, predicts this transition, whereas the cubic one retains at the nominal strength a slow cycle on which the averaged delay equation does not settle. By matching the attractor of the former, the BF normal form inherits the fast cycle and discards the spurious one while remaining a cubic normal form with an amplitude-dependent coefficient. In this regime, which is far from the onset considered in Theorem~\ref{Thm_match}, Eq.~\eqref{Eq_match} has no exact solution, and the horizons are selected by minimizing the mismatch of amplitude and frequency, Eq.~\eqref{Eq_A_E}, which leads to $T_0=1.78$ and $T_2=0.32$, that is to a much shorter memory than for the unforced cycle, in line with the faster rhythm to which the rain now responds.

\subsection{The BF normal form with jumps and noise}\label{Sec_BF_noise}
It remains to restore the random part of the forcing, that is the last term of Eq.~\eqref{Eq_split} and the white noise of Eq.~\eqref{Eq_G}, which we gather in
\be\label{Eq_N}
N(t,\xi)=iD\bigl(f(t)-f_r\bigr)\xi|\xi|^2+\sigma\dot W(t).
\ee
In the stochastic transport problem \eqref{Eq_SPDE}, this forcing displaces the critical amplitude $\xi$ of the history, whereas the normal form governs $z$. The two amplitudes are related by the projection of the lift onto the critical mode,
\be\label{Eq_chi}
\xi=\chi(z),\qquad \chi(z)=\Pi\bigl(W[z]\bigr)=z+O(|z|^2),
\ee
in which one recognizes the change of variables \eqref{Eq_xi_z}, taken here from the CM lift \eqref{Eq_A_lift}. This lift is truncated at fourth order in the sense of Eq.~\eqref{Eq_trunc_eta}, that is to the monomials $\eta^iz^j\bar z^k$ with $2i+j+k\le4$, the factor two reflecting that $\eta$ is of the order of $|z|^2$ on the cycle, Eq.~\eqref{Eq_s_eta}, and the map $\chi$ is thus the polynomial
\bea\label{Eq_chi_2}
\chi(z)=z&+\sum_{j+k=2}\bigl(P^{(0)}_{jk}+\eta P^{(1)}_{jk}\bigr)z^j\bar z^k\\
&+\sum_{j+k=3}P^{(0)}_{jk}z^j\bar z^k+\sum_{j+k=4}P^{(0)}_{jk}z^j\bar z^k,
\eea
with nothing beyond. The coefficient $P_{jk}=\Pi(W_{jk})$ is the share of the profile $W_{jk}$ that is carried by the critical mode, and $P^{(0)}_{jk}$ and $P^{(1)}_{jk}$ are the first two coefficients of its expansion in $\eta$. At second order, $P_{11}$ is the share of the mean deficit, and $P_{20}$ and $P_{02}$ are those of the ripple, with the closed forms \eqref{Eq_A_P}. The resonant monomial $z|z|^2$ is absent, since $\Pi(W_{21})=0$. The mean deficit and the ripple are thus two profiles over the delay interval, $W_{11}(\theta)$ and $W_{20}(\theta)$, of which three different readings intervene in this article. Their values at $\theta=-\tau$, which the rain reads, set the cubic coefficient of the normal form, Eqs.~\eqref{Eq_g1} and \eqref{Eq_K}, their projections onto the critical mode, $P_{11}$, $P_{20}$ and $P_{02}$, enter the map $\chi$ and thereby the action of the kicks, and their values at $\theta=0$ enter the observed depth $H(t)=W[z(t)](0)$.

What the forcing does to $z$ is then deduced from what it does to $\xi$. During a short time $dt$, the forcing displaces $\xi$ by $d\xi=N\,dt$, and the corresponding displacement $dz$ is the one that $\chi$ transforms into $d\xi$. Since $\chi$ depends on $z$ and on $\bar z$, this requirement reads, together with its complex conjugate,
\bea\label{Eq_kick_lin}
\partial_z\chi\;dz+\partial_{\bar z}\chi\;d\bar z&=d\xi,\\
\overline{\partial_{\bar z}\chi}\;dz+\overline{\partial_z\chi}\;d\bar z&=d\bar\xi,
\eea
that is a linear system of two equations for $dz$ and $d\bar z$, whose determinant is $J$ in Eq.~\eqref{Eq_J}. The elimination of $d\bar z$ gives
\bea\label{Eq_G12}
dz&=\mathcal G_1(z)\,d\xi+\mathcal G_2(z)\,d\bar\xi,\\
\mathcal G_1&=\frac{\overline{\partial_z\chi}}{J},\qquad \mathcal G_2=-\frac{\partial_{\bar z}\chi}{J}.
\eea
The addition of this displacement to Eq.~\eqref{Eq_final} leads to the stochastic BF normal form of the stochastic transport problem,
\be\label{Eq_BF_noise}
\boxed{
\begin{aligned}
\dot z&=\bigl[\lambda+i\kappa|z|^2+\mathcal K_{\rm BF}(|z|^2)|z|^2\bigr]z\\
&\quad+\mathcal G_1(z)\,N\bigl(t,\chi(z)\bigr)+\mathcal G_2(z)\,\overline{N\bigl(t,\chi(z)\bigr)},\\
H(t)&=W[z(t)](0),
\end{aligned}}
\ee
where the white noise is understood in the sense of Stratonovich, since the ordinary chain rule has been used. We recall the meaning of each of its elements.

The coefficient $\mathcal K_{\rm BF}(|z|^2)$ is that of Eq.~\eqref{Eq_KBF} at $s=|z|^2$. It gathers the feedback of rain on the critical oscillation, with the amount of memory suited to the instantaneous amplitude.

The forcing $N(t,\chi(z))$ is that of Eq.~\eqref{Eq_N} at $\xi=\chi(z)$, that is
\be\label{Eq_N_chi}
N\bigl(t,\chi(z)\bigr)=iD\bigl(f(t)-f_r\bigr)\chi(z)|\chi(z)|^2+\sigma\dot W(t).
\ee
It contains the fluctuations of the jumps around their mean, the latter being already included in the term $i\kappa|z|^2z$, together with the white noise. The jumps depend on the critical amplitude of the actual history of the cloud, which is $\chi(z)$ and not $z$, and this is why the map \eqref{Eq_chi_2} intervenes in the forcing.

The factors $\mathcal G_1(z)$ and $\mathcal G_2(z)$, given by Eq.~\eqref{Eq_G12}, convert finally the displacement of $\xi$ caused by $N$ into that of $z$. As $\chi$ is known up to fourth order, its derivatives retain the terms of order zero to three,
\bea\label{Eq_dchi_order}
\partial_z\chi&=1+\sum_{2\le 2i+j+k\le4}j\,\eta^iP^{(i)}_{jk}z^{j-1}\bar z^k+\kappa\bar z\,\partial_\nu\chi,\\
\partial_{\bar z}\chi&=\sum_{2\le 2i+j+k\le4}k\,\eta^iP^{(i)}_{jk}z^j\bar z^{k-1}+\kappa z\,\partial_\nu\chi,
\eea
where the last terms account for the dependence of the coefficients $P_{jk}$ on the rotation rate $\nu=\kappa|z|^2$. These derivatives are inserted as such into the quotients \eqref{Eq_G12}, which are not expanded further. The factors $\mathcal G_1$ and $\mathcal G_2$ are therefore consistent with the lift up to third order, and they are exactly those of the truncated map \eqref{Eq_chi_2}, so that a kick applied to $z$ through Eq.~\eqref{Eq_BF_noise} moves $\chi(z)$ by the prescribed amount. The equation is well defined as long as $J>0$, that is within the range of amplitudes over which $\chi$ is invertible.

The structure of Eq.~\eqref{Eq_BF_noise} with respect to $z$ can now be stated explicitly. We count the degrees in $z$ and $\bar z$ together, the coefficients $\mathcal K(\infty;\nu)$ and $P_{jk}$ being taken at a given rotation rate $\nu$. The deterministic part, $[\lambda+i\kappa|z|^2+\mathcal K_{\rm BF}(|z|^2)|z|^2]z$, is cubic with an amplitude-dependent coefficient. As in Eq.~\eqref{Eq_sd_exp}, it is thus a polynomial of degree five, which contains the monomials $z$, $z|z|^2$ and $z|z|^4$, and nothing else, the last one coming from the memory correction in Eq.~\eqref{Eq_KBF}, which is proportional to $|z|^2$. The stochastic part is a rational function of $z$ and $\bar z$. Each of the factors $\mathcal G_1$ and $\mathcal G_2$ is a quotient of degree three over degree six, whose numerator is a derivative of $\chi$ and whose denominator is $J=|\partial_z\chi|^2-|\partial_{\bar z}\chi|^2$. They multiply the forcing $N$, whose jump part contains $\chi|\chi|^2$, of degree twelve, while the white noise is of degree zero. For small $z$, the jumps thus act at leading order through the cubic term $iD(f-f_r)z|z|^2$, and the white noise through the additive term $\sigma\dot W$.

The factors $\mathcal G_1$ and $\mathcal G_2$ measure how the slaved response of the cloud alters the effect of a kick on the critical oscillation. For the Stuart--Landau equation, $\chi$ is the identity, so that $\mathcal G_1=1$, $\mathcal G_2=0$, and a kick has the same effect at every stage of the cycle. The first correction to this picture is obtained by keeping only the second-order terms of Eq.~\eqref{Eq_chi_2}, for which $\partial_z\chi\approx1+2P_{20}z+P_{11}\bar z$ and $\partial_{\bar z}\chi\approx P_{11}z+2P_{02}\bar z$, and therefore
\bea\label{Eq_G12_lin}
\mathcal G_1(z)&=1-2P_{20}z-P_{11}\bar z+O(|z|^2),\\
\mathcal G_2(z)&=-P_{11}z-2P_{02}\bar z+O(|z|^2).
\eea
The complete factors are used in the computations, and this expansion serves to interpret them. The corrections it reveals are linear in $z$, and they change sign from one half of the cycle to the other. The reason is that a kick, by displacing the critical oscillation, also displaces the deficit and the ripple slaved to it, and that the part of these displacements carried by the critical mode adds to that of $z$ or subtracts from it, according to the phase. On the limit cycle of Eq.~\eqref{Eq_final}, a displacement of $\xi$ along the real axis, such as those due to the white noise, results in a displacement of $z$ that is about $1.2$ times larger when the critical oscillation is at its crest, and about $0.8$ times as large when it is at its trough. The white noise, which is additive for the history of the cloud, has thus become multiplicative for the normal form, and this modulation is entirely determined by the lift.

\begin{rem}[Geometry behind the kick factors]\label{Rem_geom}
 The factors $\mathcal G_1$ and $\mathcal G_2$ are not a matter of algebra alone, as they express the geometry of the two-dimensional surface that the histories $W[z]$ describe in the space $\mathcal H$ as $z$ varies. At the steady state, this surface is tangent to the critical plane $H_{\mathfrak c}$ spanned by $\phi$ and $\bar\phi$, since $W[z]=z\phi+\bar z\bar\phi$ up to terms of higher order. Two coordinates are available on it. The first, $\xi=\Pi(W[z])$, is obtained by projecting a point of the surface onto the critical plane, and it is the one on which the forcing acts. The second, $z$, is the parameter of the lift, in which the reduced dynamics is in normal form. The two differ because the terms of higher order of $W[z]$, the first of which are the deficit and the ripple slaved to the oscillation, are not confined to the damped modes and possess a component along $\phi$, given at second order by the coefficients $P_{11}$, $P_{20}$ and $P_{02}$ of Eq.~\eqref{Eq_chi_2}, which is the term $O(|z|^2)$ of Eq.~\eqref{Eq_chi}. As a result, equal steps in $\xi$ do not correspond to equal steps in $z$, and their ratio depends on the place occupied by the cloud in its cycle, which is the origin of the factors $1.2$ and $0.8$ found above at the crest and at the trough. As long as the determinant $J$ of Eq.~\eqref{Eq_J} does not vanish, the surface is a graph over the critical plane and $\xi$ is a valid coordinate, whereas, where $J$ vanishes, the projection onto $H_{\mathfrak c}$ ceases to be one-to-one and a kick no longer designates a single history.
\end{rem}

The first line of Eq.~\eqref{Eq_BF_noise} is the state-dependent BF normal form, Eq.~\eqref{Eq_sd} of Theorem~\ref{Thm_match}, carried over to an oscillation that the jumps set in rotation. Table~\ref{Tab_corr} lists the correspondence, which follows the three parts of the theorem. For part (i), the matching condition \eqref{Eq_match} is written for the shifted eigenvalue $\lambda+i\kappa s_5$ in place of $\lambda$, and it becomes
\be\label{Eq_match_nu}
\lambda+i\kappa s_5+\mathcal K_*\,s_5=i\,\Omega_5 .
\ee
For part (ii), the coefficient $\mathcal K_*$ is sought in the form $\mathcal K(T_0,T_2;\nu_*)$, that is as the cubic coefficient produced by two finite horizons in the presence of the rotation, Eq.~\eqref{Eq_A_K}. The existence result of the theorem is limited to the vicinity of the onset, and at the nominal strength of the jumps the horizons satisfy Eq.~\eqref{Eq_match_nu} in the sense of the minimization \eqref{Eq_A_E}, with a mismatch of a few thousandths. For part (iii), the correction brought by the finite memory, that is the second term of Eq.~\eqref{Eq_KBF}, grows linearly with $|z|^2$, from zero at the steady state, where the center-manifold coefficient prevails, to $\mathcal K_*-\mathcal K(\infty;\nu_*)$ on the cycle, where the coefficient reaches its matched value $\mathcal K_*$.
\begin{table}[t]
\caption{Correspondence between the BF normal form of Theorem~\ref{Thm_match} and the deterministic part of the BF normal form with jumps and noise, Eq.~\eqref{Eq_BF_noise}. The values are for $\tau=0.85$ and, in the last column, $D=92.8$ and $f_r=0.7$.}\label{Tab_corr}
\begin{ruledtabular}
\begin{tabular}{lcc}
 & Theorem~\ref{Thm_match}, Eq.~\eqref{Eq_sd} & Eqs.~\eqref{Eq_final}, \eqref{Eq_KBF}\\\hline
Linear part & $\lambda$ & $\lambda+i\kappa s$\\
Infinite memory & $\mathcal K(\infty)=g_1$ & $\mathcal K(\infty;\kappa s)$\\
\quad on the cycle & $-(3.43+1.73\,i)$ & $-(1.70+1.17\,i)$\\
Matching condition & Eq.~\eqref{Eq_match} & Eq.~\eqref{Eq_match_nu}\\
$s_5$, $\Omega_5$ & $0.0188$, $2.310$ & $0.0407$, $4.994$\\
Matched $\mathcal K_*$ & $-(4.48+2.39\,i)$ & $-(2.07+0.41\,i)$\\
Horizons $T_0$, $T_2$ & $7.02$, $6.40$ & $1.78$, $0.32$
\end{tabular}
\end{ruledtabular}
\end{table}
This last property acquires its full significance in the presence of noise. A stochastic trajectory does not stay on the cycle on which the memory has been matched but visits all amplitudes, including those close to the steady state, and the coefficient $\mathcal K_{\rm BF}(|z|^2)$ adjusts at each instant the memory of the rain to the strength of the oscillation. The theorem thus provides the deterministic skeleton of the stochastic response, on which the second line of Eq.~\eqref{Eq_BF_noise} superimposes the kicks.

Besides the coefficient $\mathcal K_{\rm BF}$ of its first line, the mean deficit and the ripple of the cloud enter Eq.~\eqref{Eq_BF_noise} in two further places, namely in the reconstruction of $H$, through $W$, and in the action of the kicks, through $\mathcal G_1$ and $\mathcal G_2$, both being obtained from the lift \eqref{Eq_A_lift}. When only the white noise is present, $D=0$ and the first line is exactly the normal form \eqref{Eq_sd} of Theorem~\ref{Thm_match}, and when both $D$ and $\sigma$ vanish, the unforced BF normal form is recovered. The relation between the lift, the map $\chi$ and the numerical treatment of the kicks is detailed at the end of Appendix~\ref{App_drift}.

\begin{rem}[Order and origin of the noise terms]\label{Rem_noise}
 The forcing $N(t,\xi)$ of Eq.~\eqref{Eq_N} is cubic in $\xi$ through its jump part, and independent of $\xi$ through its white-noise part. In the stochastic BF normal form \eqref{Eq_BF_noise}, the terms $\mathcal G_1(z)N(t,\chi(z))$ and $\mathcal G_2(z)\overline{N(t,\chi(z))}$ depend on $z$ at an order higher than cubic, and the white noise, which is additive for $\xi$, becomes multiplicative for $z$. Both properties have the same origin, namely that the forcing acts on the coordinate $\xi$ whereas the normal form is written in the coordinate $z$ (Remark~\ref{Rem_geom}). The forcing is accordingly evaluated at $\xi=\chi(z)$, and the displacement that it imparts to $\xi$ is converted into a displacement of $z$ by $\mathcal G_1$ and $\mathcal G_2$, which are rational functions of $z$ and $\bar z$, Eq.~\eqref{Eq_G12}. The dependence of the noise terms on $z$ is thus entirely determined by the map $\chi$, that is by the component along $\phi$ of the deficit and the ripple, namely the higher-order terms $O(|z|^2)$ of Eq.~\eqref{Eq_chi}. As the jumps are piecewise constant in time, the rules of ordinary calculus apply to this change of coordinates. For the white noise, they apply in the sense of Stratonovich only, which is the sense retained in Eq.~\eqref{Eq_BF_noise}, since in the sense of It\^o a drift of order $\sigma^2$, which involves the second derivatives of the inverse of $\chi$, would have to be added. No such distinction arises for the stochastic transport problem \eqref{Eq_SPDE}, in which the white noise is additive, and the inversion \eqref{Eq_A_kick} used in the simulations, which applies each increment of the noise to $\xi$ without linearization, is consistent with this interpretation.
\end{rem}

\section{Noise-driven chaos}\label{Sec_chaos}
\subsection{Response and predictability}
\begin{figure*}[t]
\centering\includegraphics[width=\textwidth]{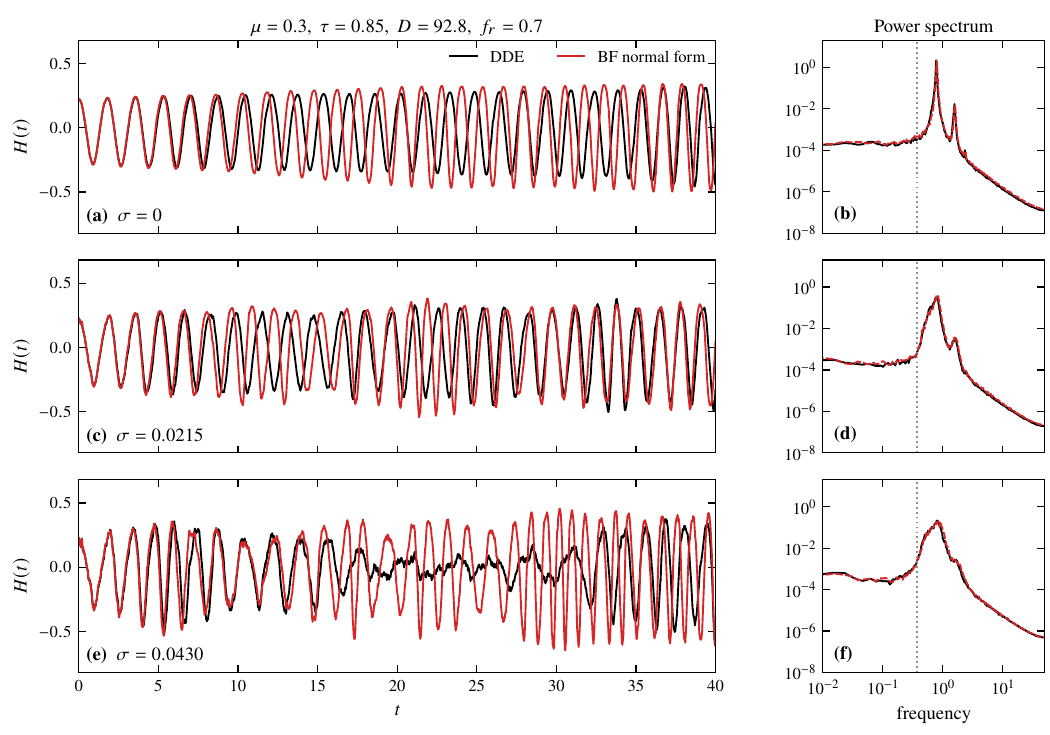}
\caption{{\bf The BF normal form follows the delay equation under the same kicks over the time of predictability, and reproduces its spectrum beyond.} Response to the forcing \eqref{Eq_G} at $\tau=0.85$, with jumps of strength $D=92.8$ and firing rate $f_r=0.7$, and with a white noise whose strength $\sigma$ increases from top to bottom. Black: delay equation, that is the stochastic transport problem Eq.~\eqref{Eq_SPDE}. Red: BF normal form with jumps and noise, Eq.~\eqref{Eq_BF_noise}. {\bf Panels (a), (c), (e):} Cloud depth anomaly $H(t)$ for one realization of the forcing, the same for both equations, which start from the same history. The two solutions remain in phase during the first oscillations (9 time units$\approx $ (leading Lyapunov exponent)$^{-1}$; see Fig.~\ref{Fig_stat}) and separate afterwards, while they exhibit the same type of variability, namely a regular oscillation without noise (a), and an oscillation of irregular amplitude, interrupted by quiet episodes, for the strongest noise (e). {\bf Panels (b), (d), (f):} Corresponding power spectra of $H$, averaged over $48$ realizations. The two sharp lines present without noise, at the frequency of the oscillation and at twice this frequency, broaden into a wide peak and a second bump as $\sigma$ increases, and the stochastic BF normal form (dashed red) captures this transformation down to the high-frequency tail. The dotted line marks the frequency of the unforced cycle, about half that of the main peak, as the jumps accelerate the rotation.}\label{Fig_resp}
\end{figure*}

We now follow the delay equation, that is the stochastic transport problem \eqref{Eq_SPDE}, and the stochastic BF normal form Eq.~\eqref{Eq_BF_noise} as they are started from the same history and subjected to the same jumps and to the same white noise, for increasing noise intensities. The episodes shown in Fig.~\ref{Fig_resp} illustrate how the response is transformed. Under the sole action of the jumps, the cloud oscillates at a nearly constant amplitude, about twice as fast as in the absence of forcing. As the noise is turned on, the oscillation becomes modulated, and at the largest intensity it alternates between vigorous episodes and quiet ones, during which the cloud lingers near its steady state before the oscillation resumes. The stochastic BF normal form goes through the same alternation, and it remains in phase with the delay equation for a duration of about nine time units. This duration is comparable to the inverse of the leading Lyapunov exponent reported below (Fig.~\ref{Fig_stat}), and the subsequent loss of phase should thus be interpreted in the light of a limited predictability, such as experienced by two solutions of the delay equation itself when they start from slightly different histories.

What persists beyond this time is the statistical signature of the response, as attested by the power spectra shown in the right panels of Fig.~\ref{Fig_resp}. When the noise increases, the sharp lines carried by the oscillation driven by the jumps alone, at its frequency and at twice this frequency, broaden into a wide peak and a second bump, as is expected from an oscillation whose phase diffuses, while a slowly decaying tail develops toward high frequencies. The BF normal form reproduces these features altogether, over more than three decades in frequency\ and with no parameter adjusted on the delay equation, which shows that a variability of broadband nature may result from a single pair of modes when the latter interacts with the rain it triggers and with the kicks it receives.

\subsection{How jumps accelerate the rotation, white noise slows it, and their combination creates chaos}
\begin{figure}[t]
\centering\includegraphics[width=\linewidth]{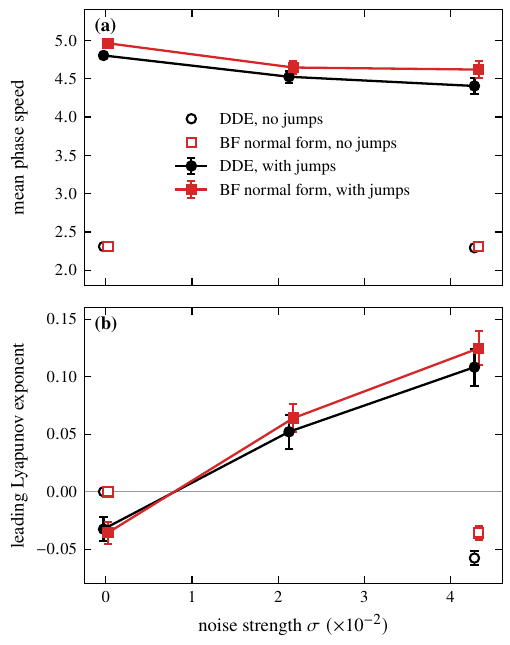}
\caption{{\bf Chaos requires both the jumps and the white noise, and the BF normal form predicts its onset.} Statistics of the response at $\tau=0.85$, as functions of the strength $\sigma$ of the white noise. Black circles: delay equation (DDE), that is the stochastic transport problem \eqref{Eq_SPDE}. Red squares: Stochastic BF normal form Eq.~\eqref{Eq_BF_noise}. Filled symbols: with jumps, $D=92.8$ and $f_r=0.7$. Open symbols: without jumps, $D=0$. {\bf Panel (a):} Mean phase speed, that is the mean rate of change of the argument of the critical amplitude $\xi$. The jumps double it, and the white noise then reduces it, as it lowers the mean-square amplitude on which the jumps act, Eq.~\eqref{Eq_speed}. {\bf Panel (b):} Leading Lyapunov exponent, positive when neighboring solutions driven by the same forcing separate. It is negative with the jumps alone (filled symbols at $\sigma=0$) and with the  white noise alone (open symbols at $\sigma=0.043$), and it becomes positive when the two are combined. The stochastic BF normal form reproduces this change of sign and the subsequent growth of the exponent. Bars: two standard errors over $48$ realizations of the forcing; symbols are slightly shifted horizontally for legibility.}\label{Fig_stat}
\end{figure}

Figure~\ref{Fig_stat}(a) reports the mean phase speed of the critical mode. The two components of the forcing act on it in opposite ways, since the jumps double it, whereas the white noise subsequently reduces it. The latter effect may seem paradoxical at first, as the white noise has no preferred direction of rotation, and its explanation lies in the dependence of the kicks on the amplitude. This dependence is made explicit by the stochastic BF normal form. With $z=|z|e^{i\vartheta}$, the first line of Eq.~\eqref{Eq_BF_noise} gives for the phase
\be\label{Eq_phase}
\dot\vartheta={\rm Im}\,\lambda+\kappa|z|^2+{\rm Im}\,\mathcal K_{\rm BF}(|z|^2)\,|z|^2+{\rm Im}\,\frac{\mathcal G_1N+\mathcal G_2\overline N}{z},
\ee
in which the second term is the mean rotation imparted by the jumps, Eq.~\eqref{Eq_nu}, while the last one stems from the part of the forcing that the decomposition \eqref{Eq_split} has left with zero mean. Since ${\rm Im}\,\mathcal K_{\rm BF}$ is of order one, and thus smaller than $\kappa=Df_r\approx 65$ by nearly two orders of magnitude, the third term is negligible next to the second. Upon averaging Eq.~\eqref{Eq_phase} in time, and as $\xi=\chi(z)$ differs from $z$ by terms of higher order only, the critical mode is predicted to rotate on average at the rate
\be\label{Eq_speed}
\bar\Omega\approx{\rm Im}\,\lambda+\kappa\,\langle|\xi|^2\rangle,
\ee
a relation that the delay equation satisfies as well, to within about one percent for both equations and at all noise intensities. The acceleration is thus due to the jumps, through the second term, while the white noise acts on the rotation only indirectly, by causing the quiet episodes observed in e.g.~Fig.~\ref{Fig_resp}(e) and thereby lowering the mean-square amplitude $\langle|\xi|^2\rangle$ on which the jumps act. The  stochastic BF normal form (Eq.~\eqref{Eq_BF_noise}) captures this subtle interplay between the two components of the forcing, with a phase speed that slightly exceeds that of the delay equation because its oscillation is itself slightly wider.

This differential rotation is also the source of chaos, as the leading Lyapunov exponent shown in Fig.~\ref{Fig_stat}(b) makes clear. With the jumps alone, the shear is strong but the amplitudes differ too little for it to operate, and the exponent is negative. With the white noise alone, the amplitudes are dispersed but the natural twist is too weak to separate their phases, and the exponent is negative as well. It is only when the two are combined that the exponent becomes positive, and it then increases with the  intensity of the white noise, as the response evolves from synchronized trajectories to noise-driven chaos. The BF normal form follows this transition, including the change of sign, within the sampling uncertainty of the estimates. The stretch-and-fold mechanism postulated in \cite{Chekroun_al22SciAdv} for the design of the forcing is therefore at work, with the right intensity, in the critical plane of the delay equation.
The comparison with the Stuart--Landau equation, summarized in Table~\ref{Tab}, helps clarify what the memory and the lift bring to the reduction. As soon as the noise is present, the Stuart--Landau equation yields a Lyapunov exponent close to that of the delay equation, which substantiates its role as a design tool: the balance between shear, dispersion and relaxation is already contained in the cubic normal form. It rotates too slowly, however, and its spectrum departs markedly from that of the delay equation, near the main peak as well as near the second bump, for the harmonics of the oscillation have no counterpart in its lift. The stochastic BF normal form (Eq.~\eqref{Eq_BF_noise}) remedies both shortcomings. The quintic CM normal form performs equally well once the noise is active, as could be anticipated from the close agreement between the memory correction and the quintic term, while under jumps alone it fails to contract neighboring trajectories as the delay equation does.
\begin{table}[t]
\caption{Jump-forced response. SL: Stuart--Landau equation with the cubic coefficient at $\tau$, as in Ref.~\cite{Chekroun_al22SciAdv}. Quintic: CM normal form. Spectral distance: mean of $|\log_{10}(P/P_{\rm DDE})|$ for frequencies in $[0.3,1.3]$ (main peak) and $[1.3,3]$ (second bump).}\label{Tab}
\begin{ruledtabular}
\begin{tabular}{lcccc}
 & DDE & SL & BF & Quintic\\\hline
\multicolumn{5}{l}{\it Phase speed}\\
$\sigma=0$ & 4.80 & 3.91 & 4.96 & 4.55\\
$\sigma=0.0215$ & 4.52 & 3.94 & 4.65 & 4.45\\
$\sigma=0.0430$ & 4.40 & 4.03 & 4.62 & 4.45\\
\multicolumn{5}{l}{\it Leading Lyapunov exponent}\\
$\sigma=0$ & $-0.033$ & $0.000$ & $-0.036$ & $0.004$\\
$\sigma=0.0215$ & $0.052$ & $0.056$ & $0.064$ & $0.064$\\
$\sigma=0.0430$ & $0.108$ & $0.102$ & $0.125$ & $0.106$\\
\multicolumn{5}{l}{\it Spectral distance, main peak / second bump}\\
$\sigma=0$ & --- & 1.09/1.14 & 0.16/0.13 & 0.28/0.14\\
$\sigma=0.0215$ & --- & 0.58/0.68 & 0.14/0.11 & 0.09/0.07\\
$\sigma=0.0430$ & --- & 0.25/0.44 & 0.13/0.11 & 0.08/0.06
\end{tabular}
\end{ruledtabular}
\end{table}
\subsection{The second spectral bump as a signature of the slaved response}
The second bump of the spectrum, which the Stuart--Landau equation leaves unexplained, can be attributed to the ripple described in Section~\ref{Sec_profiles}. Rain bursts occur twice per rotation of the critical mode, and the cloud records them through the term $W_{20}(0)z^2$ of the lift. In the presence of the mean rotation, and in the limit of infinite memory, its coefficient becomes
\bea\label{Eq_W20}
W_{20}(0)&=-\frac{e^{-2\lambda\tau}}{\mu}\Bigl[\frac{1}{\Delta(2\lambda_\nu)}+R_\nu\Bigr],\\
R_\nu&=\sum_{\ell=\lambda,\bar\lambda}\frac{1}{\Delta'(\ell)}\Bigl[\frac{1}{2\lambda_\nu-\ell_\nu}-\frac{1}{2\lambda_\nu-\ell}\Bigr],
\eea
with $\ell_\nu=\lambda_\nu$ for $\ell=\lambda$ and $\ell_\nu=\bar\lambda_\nu$ for $\ell=\bar\lambda$. A second contribution originates from the jumps themselves. The amplitude $|\xi|$ on which they act is modulated by the ripple in the course of each rotation, so that the kicks are stronger at some phases than at others, and this modulation feeds the second harmonic through a term proportional to $\nu$, given in Eq.~\eqref{Eq_A2}.

This interpretation is tested in Table~\ref{Tab2}, where the variance of $H$ in the band of the second bump is rebuilt from the critical amplitude of the delay equation, by adding the contributions one after the other. In the absence of noise, the critical oscillation accounts for almost none of this variance, the ripple brings a substantial part of it, and the modulation of the kicks most of the remainder. The second bump is thus the spectral counterpart of the egg shape of the cycle, amplified by the state dependence of the forcing, and its presence in the BF normal form indicates that the response of the damped modes remains slaved to the critical oscillation, even when the latter has become chaotic.
\begin{table}[t]
\caption{Fraction of the variance of $H$ in the band $[1.3,3]$ recovered from the critical amplitude of the delay equation, $\tau=0.85$.}\label{Tab2}
\begin{ruledtabular}
\begin{tabular}{lccc}
$\sigma$ & 0 & 0.0215 & 0.0430\\\hline
Linear lift (SL) & 0.07 & 0.19 & 0.51\\
$+\,W_{20}z^2$ & 0.41 & 0.45 & 0.66\\
$+$ mean-kick term & 0.85 & 0.85 & 0.92\\
Second harmonic, fourth-order lift & 1.02 & 1.02 & 1.04
\end{tabular}
\end{ruledtabular}
\end{table}
\section{Snapshot attractors}\label{Sec_snap}
A positive Lyapunov exponent tells that neighboring states separate, without revealing the geometry that this separation creates in the space of histories. The latter is unveiled by snapshot attractors \cite{romeiras1990multifractal,csg11,bodai2011}, that is by the sets occupied at a given time by solutions that have started from different initial states and have been driven by the same realization of the forcing. We thus let evolve a large ensemble of histories, initially distributed over all the phases of the limit cycle of Eq.~\eqref{Eq_final}, that is of the cycle set in rotation by the mean of the jumps, under a single realization of the jumps and of the white noise, once with the stochastic transport problem, Eq.~\eqref{Eq_SPDE}, and once with the stochastic BF normal form, Eq.~\eqref{Eq_BF_noise}, lifted to the space of histories.

\begin{figure*}[t]
\centering\includegraphics[width=\textwidth]{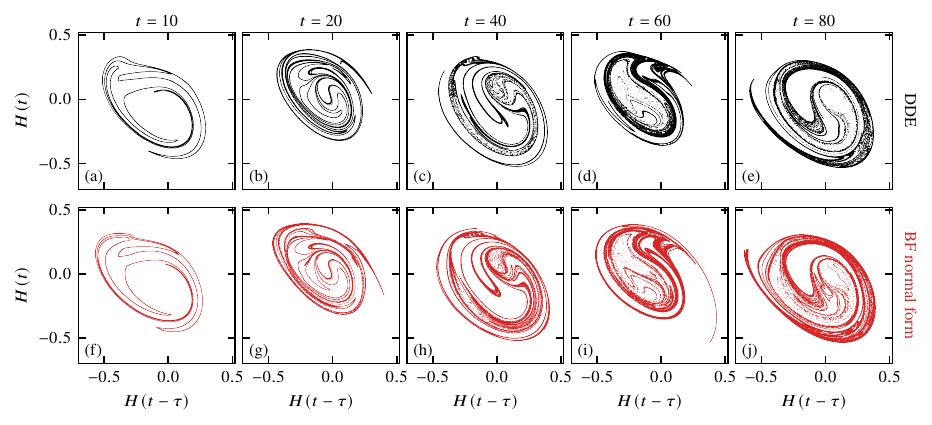}
\caption{{\bf The stochastic BF normal form stretches and folds nearby-cycle states as the delay equation does.} Positions in the plane $(H(t-\tau),H(t))$, at the times indicated, of $198\,000$ solutions that start at $t=0$ from as many phases of the limit cycle of Eq.~\eqref{Eq_final}, and that all experience the same realization of the jumps and of the white noise ($\tau=0.85$, $D=92.8$, $f_r=0.7$, $\sigma=0.043$). {\bf Panels (a)--(e):} Delay equation, that is the stochastic transport problem \eqref{Eq_SPDE}. {\bf Panels (f)--(j):} Stochastic BF normal form Eq.~\eqref{Eq_BF_noise}, from the same initial histories, obtained by the lift \eqref{Eq_A_lift}, and with the same realization of the forcing. The initial ring is drawn out into tongues by the shear (a, f), which are then folded and wound around the steady state (b, g), until the solutions gather on a layered set that deforms in time with the forcing and no longer retains the memory of the initial ring (c--e, h--j). The main folds occur at nearly the same places at each of these times in the two rows, although the reduced equation involves a single complex amplitude.}\label{Fig_snap}
\end{figure*}

The sequence displayed in Fig.~\ref{Fig_snap} shows the fabric of the attractor in the plane $(H(t-\tau),H(t))$. The initial ring is first drawn out by the shear into long tongues, as the portions of the ring that the noise has moved outward rotate ahead of the others (panels a and f). While these tongues wind around the steady state, they are folded by the relaxation toward the cycle and brought next to one another, and the repetition of this process along the realization ends up in a layered set, whose arms spiral around regions left void by the dynamics (panels c--e and h--j). At this stage, the initial ring is forgotten: another ring, of smaller amplitude, leads to the same set. Such patterns, reminiscent of those that a tracer forms when it is stirred by a chaotic flow \cite{aref1984stirring}, were obtained in \cite{Chekroun_al22SciAdv} from the transport problem in the infinite-dimensional space of histories. It is remarkable that they emerge here, fold after fold and at the same times, from an equation for a single complex amplitude.

This agreement carries a precise meaning. As the BF normal form is planar, its snapshot attractor is, in the space of histories, the image of a planar set by the lift, and the resemblance between the two rows of Fig.~\ref{Fig_snap} therefore indicates that the horseshoe-like structures of the delay equation are formed, for their main part, in the critical plane, the damped modes contributing to their appearance rather than to their formation. To assess this resemblance, we computed the proportion of points of each attractor that lie in the immediate vicinity of the other, at a distance less than $0.02$. Averaged over eight instants of the realization, this proportion amounts to $90\%$ for the delay equation and to $79\%$ for the BF normal form, when it drops to about one half for attractors taken at different instants, which confirms that the BF normal form follows the deformation of the attractor in the course of time and not merely its overall extent.

The differences between the two attractors are instructive in their own right. The folds are placed correctly, but the points are distributed differently along them, as the overlap of the two densities, although about three times larger than for attractors taken at different instants, remains below $40\%$. An error on the phase displaces a point along a fold much more than across it, and the skeleton of the attractor is for this reason more robust than the measure it supports. Occasionally, the discrepancy extends to the skeleton itself, as for the long filament extruded by the BF normal form in panel (i), or for a brief episode around $t=15$, not shown, during which most of its points lie away from the attractor of the delay equation, before the two sets meet again. Such episodes are temporary for this realization, and they suggest that the damped modes regain for a while some autonomy with respect to the critical oscillation, before being slaved to it anew.

\section{Discussion}\label{Sec_disc}
We asked at the outset how much of the nonlinear stochastic response of a delay equation is already contained in the dynamics of its critical mode. For the cloud--rain oscillations examined here, the answer is that this mode carries the essential part of it, once the interactions slaved to it are given the right amount of memory. Memory matters in this mode reduction for a definite reason. When the damped modes are assumed to have adjusted to the critical one over an infinite time, as in the Stuart--Landau equation, the reduced equation misses the limit cycle by more than a third of its area (Fig.~\ref{Fig_cycle}) and attaches the isochrons to the wrong places of it, whereas a finite memory (Fig.~\ref{Fig_iso}), selected from the equation itself and adjusted to the amplitude of the oscillation, restores both, once the slaved response is also retained in the lift. The planar equation obtained in this way (Eq.~\eqref{Eq_BF_noise}) matches the limit cycle of the delay equation and its isochrons (Fig.~\ref{Fig_iso}), it follows the stochastic solutions over the time during which they are predictable, and it shares beyond that time their spectrum (Fig.~\ref{Fig_resp}), their transition to chaos (Fig.~\ref{Fig_stat}), and the main folds of their snapshot attractors (Fig.~\ref{Fig_snap}). These successes are not independent of one another. The isochrons decide what each kick does to the phase, and since they are placed correctly from the vicinity of the steady state to beyond the cycle, the errors made at each kick remain small enough for the stretching and folding to take place where, and when, the delay equation performs them.

This response is moreover predicted without data. No solution of the delay equation, forced or unforced, was used to derive the reduced equation, whose coefficients, memory horizons, lift and kick factors follow from the delay equation and from the parameters of the forcing by means of explicit formulas and of the solution of small algebraic problems. In our previous works, the horizons were optimized on solutions of the full system \cite{CLM20_closure,chekroun2023optimal}. Here, attractor matching replaces these solutions by the limit cycle of a normal form of higher order, and the mean of the jumps is incorporated in the same manner before any random path is drawn. That an equation derived in this way anticipates the acceleration of the oscillation by the jumps, its slowing down by the (white) noise, the change of sign of the Lyapunov exponent (Fig.~\ref{Fig_stat}), and the instants and places at which the snapshot attractor folds (Fig.~\ref{Fig_snap}), shows that the nonlinear response to stochastic perturbations is encoded in the deterministic interactions, and that it can be read from them before it has ever been observed. This property is valuable for forcings whose statistics may change, a situation in which a model trained on past responses is the least reliable.

What memory brings to the reduction can be read in Theorem~\ref{Thm_match}. A center manifold assumes that the damped modes have had an infinite time to adjust, and at cubic order the rain that they produce is then too weak to limit the oscillation at its actual amplitude. The usual remedy consists of adding terms of higher order. A finite horizon offers another one, which has a physical content: the cloud recalls only its recent showers, whose resonance with the oscillation deepens the mean deficit read by the rain and thereby enhances the depletion. The two remedies are equivalent on the cycle, by construction, and nearly so away from it, as the dependence of the memory on the amplitude plays the role of the quintic term. The BF normal form does not surpass in this respect the quintic CM normal form from which its horizons are determined, and the interest of the correspondence lies elsewhere. It replaces a coefficient, of which little can be said beyond its value, by two durations that belong to identified mechanisms, one attached to the mean thinning of the cloud and the other to its ripple. It also keeps the structure of a cubic normal form, with a coefficient that depends on the amplitude, in which the feedback of rain on the critical oscillation remains visible when jumps and noise are added.

These features set the BF approach apart from the reductions based on stochastic homogenization, such as the stochastic mode reduction of \cite{majda2001mathematical} used in climate dynamics. In the latter, the unresolved variables are represented by a stochastic process and eliminated in the limit of an infinite separation of time scales, which yields for the resolved variables a Markovian equation endowed with nonlinear corrections of the drift and with multiplicative noises. No such separation is assumed here. The corrections of the drift that result from an instantaneous adjustment of the unresolved variables correspond, in the present setting, to the limit of infinite horizons, namely to the coefficient $\mathcal K(\infty)$, and it is precisely by keeping the horizons finite, and by selecting them through attractor matching, that the limit cycle and its isochrons are recovered away from the onset, while the noise terms of the reduced equation are those of the original problem expressed in the variable of the normal form (Remark~\ref{Rem_noise}).

From the viewpoint of cloud physics, these results attribute distinct signatures to each ingredient of the variability. The mean deficit and the ripple, which give the cycle its flattened crest and its elongated trough, are the imprint left by rain on the history of the cloud, and the second bump of the spectrum is their counterpart in the frequency domain. The intermittency of rain, represented by the jumps, accelerates the oscillation and shears its phases, while turbulence disperses its amplitudes and, by letting the cloud linger near its steady state, slows the rotation down. Neither suffices to generate chaos, which requires both. An irregular succession of vigorous and quiet episodes, endowed with a broadband spectrum, may thus result from a small number of interacting ingredients, and need not be the sign of a large number of active degrees of freedom. The planar equation indicates in addition for how long such a succession can be anticipated, since the time over which it remains in phase with the delay equation is comparable to that set by the leading Lyapunov exponent.

The reduction has limits, which the analysis itself helps locate. The first one comes from the relaxation toward the cycle. The leading nontrivial Floquet multiplier of the delay equation decreases as the delay increases and changes sign near $\tau=0.98$ (Fig.~\ref{Fig_cycle}d), beyond which perturbations alternate sides from one period to the next. No autonomous planar equation can reproduce this alternation, irrespective of its order or of its memory, even though the shape of the cycle remains well predicted. The regime $\tau=1$ studied in \cite{Chekroun_al22SciAdv} lies just past this change, and it calls for a reduced system in which a damped mode is promoted to the rank of a resolved variable next to the critical one. The BF approach lends itself to this extension, as the backward integration is not restricted to a single pair of modes \cite{CLM20_closure,chekroun2023optimal}, and the matching could then involve the Floquet multiplier in addition to the amplitude and the frequency of the cycle. The brief episodes during which the snapshot attractors of the two equations part suggest that such a variable is already solicited intermittently at $\tau=0.85$.

The second limit concerns the variable by which the state is described. For outward kicks that exceed the amplitude of the cycle by about one third, the determinant \eqref{Eq_J} vanishes near the crest, and the critical amplitude no longer determines the history that the lift is supposed to rebuild. This limitation is that of a lift expanded in powers of $z$ and $\bar z$, and increasing the order does not remove it, as the quintic CM normal form encounters it for smaller kicks than the BF one. A lift built around the cycle rather than around the steady state, from the phase and the distance to the cycle measured along the isochrons, in the spirit of the parameterization method \cite{cabre2005parameterization,haro2016parameterization}, would be better suited to strong kicks. A related question is that of error estimates. Theorem~\ref{Thm_match} controls the unforced dynamics near the onset of the oscillation, whereas the accuracy observed under jumps and noise rests here on computations, and a bound on the distance between the solutions of the transport problem and those of the reduced equation, over the time of predictability, remains to be established.

Nothing in the construction is specific to clouds. The horizons, the coefficients and the lift are obtained from the characteristic function and from the nonlinearity evaluated on exponentials, without any integration of the delay equation, and the approach should therefore apply to other scalar delay equations with an isolated pair of critical roots, as well as to systems and to several delays at the price of heavier formulas. The oscillations of the Suarez and Schopf model, for which effective reduced equations were derived in \cite{chekroun2024effective}, are a natural candidate, since the El Ni\~no--Southern Oscillation is precisely thought of as a delayed response of the ocean subject to irregular atmospheric kicks. As the isochrons are available in explicit form, one may also reverse the point of view adopted here, and seek the perturbations that produce a prescribed change of phase, a question of phase sensitivity that global isochrons make it possible to address far from the cycle \cite{mauroy2014global,nakao2016phase}, or that prevent neighboring states from being torn apart. Whether for predicting such responses or for shaping them, what matters, when a system is reduced to its critical mode, is to know how long the modes slaved to this mode remember, and the present results show that this information can be extracted from the original equation itself.

\medskip
\paragraph*{\bf Data availability statement.} 
The data that support the findings of this study are available from the corresponding author upon reasonable request.

\medskip
\paragraph*{\bf Acknowledgments.} 
The authors are most grateful to Ilan Koren for many insightful discussions on the
cloud--rain delay model and on cloud physics in general.
This work has been supported by the European Research Council (ERC) under the European Union's Horizon 2020 research and innovation program (grant agreement No.~810370), by the Knell Family Institute for Artificial Intelligence, Weizmann Institute of Science, and by the Institute for Environmental Sustainability (IES) at the Weizmann Institute of Science. This work has also been partially supported by the Office of Naval Research (ONR) Multidisciplinary University Research Initiative (MURI) Grant N00014-20-1-2023, and by the National Science Foundation Grant  DMS-2407483 and DMS-2407484.

\appendix
{\small
\section{Drifted normal form and fourth-order lift}\label{App_drift}
\subsection{Linear operator with the mean rotation}
With the forcing~\eqref{Eq_G} restricted to its mean, the stochastic transport problem \eqref{Eq_SPDE} becomes
\be\label{Eq_A_mean}
\dot u=\mathcal Au+\mathcal B(u)+i\kappa|\xi|^2\bigl(\xi\phi-\bar\xi\bar\phi\bigr),\qquad \xi=\Pi(u).
\ee
The rotation $\nu=\kappa|z|^2$ is kept in the linear operator,
\be\label{Eq_Anu}
\mathcal A_\nu u=\mathcal Au+i\nu\bigl(\Pi(u)\phi-\overline{\Pi(u)}\,\bar\phi\bigr).
\ee
This amounts to shifting the critical eigenvalue to $\lambda_\nu=\lambda+i\nu$, while the critical mode $\phi$, the splitting~\eqref{Eq_split_space} and the restriction to $H_{\mathfrak f}$ are left unchanged. What remains of the mean kick, namely $i\kappa(|\xi|^2-|z|^2)\xi\,\phi$ and its complex conjugate, is expanded according to
\bea\label{Eq_Cjk}
\xi&=\sum_{j+k\ge1}P_{jk}z^j\bar z^k,\qquad P_{jk}=\Pi(W_{jk}),\\
(|\xi|^2-|z|^2)\xi&=\sum_{j+k\ge4}C_{jk}z^j\bar z^k .
\eea
As $\xi=z+O(|z|^2)$, the cubic terms cancel and this remainder starts at fourth order.

\subsection{Homological equations}
The parameterization $u=W[z]$, $\dot z=zg(|z|^2)$, now with $g(s)=\lambda_\nu+g_1s+g_2s^2+\cdots$, satisfies Eq.~\eqref{Eq_homol} with two changes: $\lambda$ is replaced by $\lambda_\nu$ and $\mathcal A$ by $\mathcal A_\nu$ on the left-hand side, and the source
\be\label{Eq_A_source}
i\kappa\bigl(C_{jk}\,\phi-\overline{C_{kj}}\,\bar\phi\bigr)
\ee
is added to the right-hand side. The condition $\Pi(W_{k+1,k})=0$ is maintained. These equations are solved at fixed $\nu$, which is subsequently set to $\kappa|z|^2$. This last step amounts to neglecting the term $\dot\nu\,\partial_\nu W$, which is of sixth order since $\dot\nu=2\nu\,{\rm Re}\,g$, and which vanishes on the cycle.

At second order, the source does not contribute and the solution is explicit. With $m_{20}=2\lambda_\nu$ and $m_{11}=2{\rm Re}\,\lambda$,
\bea\label{Eq_A_W2}
W_{jk}(\theta)=F_{jk}\Bigl\{&\frac{e^{m_{jk}\theta}}{\Delta(m_{jk})}+\sum_{\ell=\lambda,\bar\lambda}\frac{e^{\ell\theta}}{\Delta'(\ell)}\\
&\times\Bigl[\frac{1}{m_{jk}-\ell_\nu}-\frac{1}{m_{jk}-\ell}\Bigr]\Bigr\},
\eea
where $\ell_\nu=\lambda_\nu$ for $\ell=\lambda$, $\ell_\nu=\bar\lambda_\nu$ for $\ell=\bar\lambda$, and $F_{jk}$ is given by Eq.~\eqref{Eq_Fjk}. The corresponding critical components are
\bea\label{Eq_A_P}
P_{20}&=\frac{F_{20}}{\Delta'(\lambda)\,\lambda_\nu},\qquad P_{11}=\frac{F_{11}}{\Delta'(\lambda)\,(m_{11}-\lambda_\nu)},\\
P_{02}&=\frac{\overline{F_{20}}}{\Delta'(\lambda)\,(2\bar\lambda_\nu-\lambda_\nu)} .
\eea

\subsection{Finite memory with the mean rotation}
This section derives the coefficient \eqref{Eq_KBF} of the main text. It follows step by step the path that leads there from the BF system \eqref{Eq_BF_DDE} to the cubic normal form \eqref{Eq_K} and to its matching, the rotation rate $\nu$ being held at its value at time $t$. All the formulas below reduce to their counterparts of Section~\ref{Sec_BF} when $\nu=0$.

\medskip\noindent{\it BF system.} The critical oscillation now rotates at the shifted rate, and the slaved response evolves under $\mathcal A_\nu$. In place of Eq.~\eqref{Eq_BF_DDE}, one has, for $s\in[t-T,t]$,
\bea\label{Eq_A_BF}
\frac{d\zeta}{ds}&=\lambda_\nu\zeta,\qquad \zeta(t)=z,\\
\frac{dq}{ds}&=\mathcal A_\nu q+\Bigl(0,-\frac1\mu\bigl[2\,{\rm Re}\bigl(e^{-\lambda\tau}\zeta(s)\bigr)\bigr]^2\Bigr),\quad q(t-T)=0.
\eea
The factor $e^{-\lambda\tau}$ is that of the unforced case, since the critical mode $\phi$ is left unchanged by the rotation, and so are the rain strengths $F_{jk}$ of Eq.~\eqref{Eq_Fjk}.

\medskip\noindent{\it Profiles of finite memory.} The response of the cloud to a unit impulse of growth received a time $s$ earlier is $G_0(s+\theta)$ in the unforced case. Its critical component, $e^{\lambda s}\phi/\Delta'(\lambda)$ and its conjugate, is now multiplied by $e^{i\nu s}$ and by its conjugate, whereas its damped part is unaffected. The response becomes
\be\label{Eq_A_X}
G_\nu(s,\theta)=G_0(s+\theta)+2\,{\rm Re}\Bigl[\frac{e^{\lambda(s+\theta)}}{\Delta'(\lambda)}\bigl(e^{i\nu s}-1\bigr)\Bigr],
\ee
and the profiles \eqref{Eq_WBF} and their critical components \eqref{Eq_P} are replaced by
\bea\label{Eq_A_WT}
W^{T}_{jk}(\theta;\nu)&=F_{jk}\int_0^Te^{-m_{jk}s}\,G_\nu(s,\theta)\,ds,\\
P^{T}_{jk}(\nu)&=\frac{F_{jk}}{\Delta'(\lambda)}\,\frac{1-e^{-(m_{jk}-\lambda_\nu)T}}{m_{jk}-\lambda_\nu},
\eea
with $m_{11}=2{\rm Re}\,\lambda$, $m_{20}=2\lambda_\nu$ and $m_{02}=2\bar\lambda_\nu$. As $T\to\infty$, they tend to the profiles \eqref{Eq_A_W2} and to their components \eqref{Eq_A_P}.

\medskip\noindent{\it Cubic BF normal form.} The projection of the transport problem onto the critical mode, Eq.~\eqref{Eq_xi_dot}, becomes
\be\label{Eq_A_xi}
\dot\xi=\lambda_\nu\xi+i\kappa\bigl(|\xi|^2-|z|^2\bigr)\xi-\frac{u(-\tau)^2}{\mu\Delta'(\lambda)} .
\ee
The second term is of fourth order, by Eq.~\eqref{Eq_Cjk}, and it does not contribute to the cubic coefficient. The steps that lead from Eq.~\eqref{Eq_u_tau} to Eq.~\eqref{Eq_K} therefore apply without change, and they give $\dot z=[\lambda_\nu+\mathcal K(T_0,T_2;\nu)|z|^2]z$, with
\bea\label{Eq_A_K}
\mathcal K(T_0,T_2;\nu)=-\frac{2}{\mu\Delta'(\lambda)}\Bigl[&e^{-\lambda\tau}W^{T_0}_{11}(-\tau;\nu)\\
&+e^{-\bar\lambda\tau}W^{T_2}_{20}(-\tau;\nu)\Bigr].
\eea
The coefficient \eqref{Eq_K} is recovered for $\nu=0$. For infinite horizons, one obtains $\mathcal K(\infty;\nu)$ by using the profiles \eqref{Eq_A_W2} in this expression. It is the cubic coefficient $g_1$ of the CM normal form with the mean rotation, and it generalizes Eq.~\eqref{Eq_g1}, to which it reduces for $\nu=0$.

\medskip\noindent{\it Attractor matching.} Let $s_5$ and $\Omega_5$ be the squared amplitude and the frequency of the cycle of the quintic CM normal form with the mean rotation, and $\nu_*=\kappa s_5$. With the coefficient $\mathcal K(T_0,T_2;\nu_*)$, the cubic BF normal form has a cycle of squared amplitude and frequency
\bea\label{Eq_A_cycle}
s&=-\frac{{\rm Re}\,\lambda}{{\rm Re}\,\mathcal K(T_0,T_2;\nu_*)},\\
\Omega&={\rm Im}\,\lambda+\bigl[\kappa+{\rm Im}\,\mathcal K(T_0,T_2;\nu_*)\bigr]s .
\eea
Requiring $s=s_5$ and $\Omega=\Omega_5$ amounts to Eq.~\eqref{Eq_match_nu}, which is the condition \eqref{Eq_match} of Theorem~\ref{Thm_match} for the shifted eigenvalue. Near the onset, and without rotation, this condition is solved exactly by means of Eqs.~\eqref{Eq_T_select}. At $D=92.8$, no pair of horizons satisfies it exactly, and we select the pair that minimizes
\be\label{Eq_A_E}
\mathcal E=\Bigl(\frac{s-s_5}{s_5}\Bigr)^2+\Bigl(\frac{\Omega-\Omega_5}{\Omega_5-{\rm Im}\,\lambda}\Bigr)^2 .
\ee
The minimum is $\mathcal E=4.5\times10^{-6}$, reached at $T_0=1.78$ and $T_2=0.32$, and the matched coefficient is $\mathcal K_*=\mathcal K(T_0,T_2;\nu_*)=-(2.07+0.41\,i)$, whereas the center-manifold coefficient on the same cycle is $\mathcal K(\infty;\nu_*)=-(1.70+1.17\,i)$.

\medskip\noindent{\it State dependence.} The last step is that of part (iii) of Theorem~\ref{Thm_match}. The correction due to the finite memory, $\mathcal K_*-\mathcal K(\infty;\nu_*)$, is weighted by $s/s_5$ and added to the center-manifold coefficient at the current rotation rate, $\mathcal K(\infty;\kappa s)$, which yields the coefficient \eqref{Eq_KBF}. The horizons enter this coefficient through $\mathcal K_*$ only, for keeping them fixed while $\nu$ varies with $s$ would make $\mathcal K(T_0,T_2;\kappa s)$ oscillate with the amplitude, and thereby create cycles that the delay equation does not possess. The situation differs in this respect from that of Theorem~\ref{Thm_match}, in which the coefficient is produced at every amplitude up to the cycle by the BF system \eqref{Eq_BF_sdT}. With the mean rotation, the BF system \eqref{Eq_A_BF} provides the two coefficients between which Eq.~\eqref{Eq_KBF} interpolates, for infinite horizons and for the horizons matched on the cycle, while no pair of horizons reproduces the interpolated value at some intermediate amplitudes.

\subsection{Fourth-order lift}
The mean kick first reaches the lift at fourth order, through the coefficients
\bea\label{Eq_A_C4}
C_{40}&=\overline{P_{02}},\quad C_{31}=P_{20}+\overline{P_{11}},\quad C_{22}=P_{11}+\overline{P_{20}},\\
C_{13}&=P_{02},\quad C_{04}=0 .
\eea
A lift truncated at third order would miss this effect, and with it a part of the phase of the forced solution. For the monomial $z^3\bar z$, the source~\eqref{Eq_A_source} contributes to $H$ the term $2{\rm Re}[A_\nu z^2]$, with
\be\label{Eq_A2}
A_\nu=i\nu\Bigl[\frac{P_{20}+\overline{P_{11}}}{m_{31}-\lambda_\nu}-\frac{\overline{P_{02}}}{m_{31}-\bar\lambda_\nu}\Bigr],\quad m_{31}=3\lambda_\nu+\bar\lambda_\nu .
\ee
This is the contribution of the mean kick to the second harmonic listed in Table~\ref{Tab2}.

The lift used for the BF normal form is
\be\label{Eq_A_lift}
H_t=\sum_{2i+j+k\le4}\eta^i\,W^{(i)}_{jk}\,z^j\bar z^k,
\ee
where $W^{(i)}_{jk}$ are the coefficients of the expansion of $W_{jk}$ in $\eta$, taken in time units of the delay, that is, at fixed $\kappa\tau$ and $\nu\tau$. This lift contains the quartic terms together with the first correction in $\eta$ of the linear and quadratic ones, while the BF equation~\eqref{Eq_final} remains the same. The coefficients $W^{(i)}_{jk}$ are obtained by polynomial interpolation of the solutions of the homological equations at nine delays around $\tau_c$.

\subsection{From the lift to the map $\chi$ and to the kicks}\label{App_kicks}
The lift \eqref{Eq_A_lift} determines the map $\chi$ of Eq.~\eqref{Eq_chi}, by which the forcing enters the normal form \eqref{Eq_BF_noise}. As $\chi(z)$ is the critical amplitude of the history $W[z]$, it suffices to apply $\Pi$ to the lift term by term. The function $W_{jk}(\theta)$ is then replaced by the number $P_{jk}=\Pi(W_{jk})$ already introduced in Eq.~\eqref{Eq_Cjk}, and one obtains
\be\label{Eq_A_chi}
\chi(z)=\sum_{2i+j+k\le4}\eta^i\,P^{(i)}_{jk}\,z^j\bar z^k,
\ee
where the $P^{(i)}_{jk}$ are the coefficients of the expansion of $P_{jk}$ in $\eta$, defined as in Eq.~\eqref{Eq_A_lift}. The monomial $z$ has the coefficient $P_{10}=\Pi(\phi)=1$, while $\bar z$ and $z|z|^2$ are absent, since $\Pi(\bar\phi)=0$ and $\Pi(W_{21})=0$. The quadratic coefficients are those of Eq.~\eqref{Eq_A_P}, and the quartic ones carry the effect of the mean kick described above. Written out, this sum is Eq.~\eqref{Eq_chi_2}, and its derivatives, from which the factors \eqref{Eq_G12} are formed, are those of Eq.~\eqref{Eq_dchi_order}.

In the simulations, Eq.~\eqref{Eq_BF_noise} is integrated by alternating its two contributions. Over each time step, $z$ is first advanced by the deterministic part \eqref{Eq_final}. The kick $\delta\xi$ received during the step is then applied where it acts physically, that is on $\xi=\chi(z)$, and the new amplitude $z^+$ is the solution of
\be\label{Eq_A_kick}
\chi(z^+)=\chi(z)+\delta\xi .
\ee
For a small kick, the linearization of this equation is the system \eqref{Eq_kick_lin}, whose solution $z^+-z=\mathcal G_1\,\delta\xi+\mathcal G_2\,\overline{\delta\xi}$ is the second line of Eq.~\eqref{Eq_BF_noise}. Equation~\eqref{Eq_A_kick} is solved by Newton iterations, each of which uses the same factors $\mathcal G_1$ and $\mathcal G_2$, applied to the residual, so that the effect of a kick is accounted for without linearization. 
The kicks that would carry $\xi$ beyond the curve on which $J$ vanishes, where Eq.~\eqref{Eq_A_kick} has no solution close to $z$, account for less than $0.4\%$ of all kicks and are discarded.

\section{Numerical method for the stochastic transport problem}\label{App_num}
\subsection{From the transport problem to delay equations}
The stochastic transport problem \eqref{Eq_SPDE} can be integrated without discretizing the derivative in $\theta$, and hence without the numerical diffusion that such a discretization entails, because its characteristics are straight lines. A state that leaves the boundary $\theta=0$ at time $t+\theta$ travels at unit speed toward larger lags, and collects on its way the kicks distributed along $\phi$ and $\bar\phi$. Writing $F(s)$ for $F(s,\xi(s))$, the history at time $t$ is thus given by
\be\label{Eq_B_char}
u(t,\theta)=H(t+\theta)+2\,{\rm Re}\Bigl[e^{\lambda\theta}\int_{t+\theta}^{t}e^{\lambda(t-s)}F(s)\,ds\Bigr],
\ee
as long as $t+\theta\ge0$. The first term is the past of the cloud, as it was recorded, while the second is the revision of this past by the kicks received since then, which act on the entire history.

For the dynamics, only the value of Eq.~\eqref{Eq_B_char} at $\theta=-\tau$ matters, since it determines the rain. Denoting this value by $Y(t)=u(t,-\tau)$, and the integral at $\theta=-\tau$ by $J(t)$, the transport problem is equivalent to the system
\bea\label{Eq_B_sys}
\dot H&=-H-\alpha Y-\tfrac1\mu Y^2+2\,{\rm Re}\,F,\\
\dot\xi&=\lambda\xi-\frac{Y^2}{\mu\Delta'(\lambda)}+F,\\
\dot J&=\lambda J+F-e^{\lambda\tau}F(t-\tau),\\
Y&=H(t-\tau)+2\,{\rm Re}\bigl[e^{-\lambda\tau}J\bigr],
\eea
with $F=iDf(t)\xi|\xi|^2+\sigma\dot W$. The first equation is the boundary condition of Eq.~\eqref{Eq_SPDE}, the second is Eq.~\eqref{Eq_xi_dot} supplemented by the forcing, and the third results from differentiating $J$, the last term removing the kicks that are older than one delay. In the absence of forcing, $J$ vanishes and the cloud--rain delay equation \eqref{Eq_DDE} is recovered.

\subsection{Time stepping}
The time step $\delta t$ is a fraction of the duration $\Delta t$ of a slot, chosen such that $\tau=m\,\delta t$ for an integer $m$, so that the delayed values fall on the grid $t_n=n\,\delta t$. The forcing is applied at the end of each step, and we denote by a superscript $-$ the values that precede it. Between two kicks, the linear terms are integrated exactly and the rain is treated by the trapezoidal rule. With $R(Y)=\alpha Y+Y^2/\mu$, this gives
\bea\label{Eq_B_step}
Y^-_{n+1}&=H^-_{n+1-m}+2\,{\rm Re}\bigl[e^{-\lambda\tau}e^{\lambda\delta t}J_n\bigr],\\
H^-_{n+1}&=e^{-\delta t}H_n-\tfrac{\delta t}2\bigl[e^{-\delta t}R(Y_n)+R(Y^-_{n+1})\bigr],\\
\xi^-_{n+1}&=e^{\lambda\delta t}\xi_n-\frac{\delta t}{2\mu\Delta'(\lambda)}\bigl[e^{\lambda\delta t}Y_n^2+(Y^-_{n+1})^2\bigr].
\eea
The scheme is explicit, as $Y^-_{n+1}$ involves past values only. The jumps preserve the modulus of $\xi$, and their effect over a step is therefore an exact rotation, to which the increment $\delta W_{n+1}$ of the Brownian motion is added,
\be\label{Eq_B_kick}
\delta\xi_{n+1}=\bigl(e^{iDf(t_n)|\xi^-_{n+1}|^2\delta t}-1\bigr)\xi^-_{n+1}+\sigma\,\delta W_{n+1}.
\ee
The kick is then transmitted to the three variables,
\bea\label{Eq_B_update}
H_{n+1}&=H^-_{n+1}+2\,{\rm Re}\,\delta\xi_{n+1},\\
\xi_{n+1}&=\xi^-_{n+1}+\delta\xi_{n+1},\\
J_{n+1}&=e^{\lambda\delta t}J_n+\delta\xi_{n+1}-e^{\lambda\tau}\delta\xi_{n+1-m}.
\eea
As the critical mode is unstable, the errors made in the recursions for $\xi$ and $J$ would grow at the rate ${\rm Re}\,\lambda$. To prevent this, both variables are recomputed every half unit of time from the history itself, rebuilt by means of the discrete counterpart of Eq.~\eqref{Eq_B_char}, and projected according to Eq.~\eqref{Eq_proj} with Simpson's rule. The correction brought by this operation is of the order of $10^{-6}$.

We take $\delta t=\Delta t/4=2.5\times10^{-3}$, that is $340$ steps per delay. In the absence of forcing, the solution started on the limit cycle departs from it by $10^{-5}$ after six periods, and this error is divided by four when the step is halved, as expected from a scheme of second order. In the presence of jumps and noise, two solutions computed with $\delta t$ and $\delta t/2$ for the same forcing eventually separate, as chaos amplifies their difference, and it is on statistics that the convergence is to be assessed: for $\sigma=0.043$, halving the step changes the mean phase speed by about one percent at most, and the leading Lyapunov exponent by less than its standard error.

\subsection{Protocol of the comparisons}
The BF normal form \eqref{Eq_BF_noise} is integrated as described in Appendix~\ref{App_kicks}, with the kick obtained from Eq.~\eqref{Eq_B_kick} by replacing $f$ by $f-f_r$, the mean of the jumps being already contained in Eq.~\eqref{Eq_final}. The delay equation and the reduced ones are driven by the same realizations of the variables $U_n$ and of the Brownian motion. When jumps are present, the initial history of the delay equation is the lift of the initial state of the BF normal form, so that both start from the same cloud.

The statistics of Section~\ref{Sec_chaos} are obtained from $48$ independent realizations of the forcing over $150$ units of time, the first $20$ of which are discarded. The phase speed is the mean rate of change of the argument of $\xi$. The power spectra are computed from $H$ with a Hann window, and averaged over the realizations. The leading Lyapunov exponent is estimated by following, under the same forcing, a pair of solutions that are initially $10^{-7}$ apart. Their distance is measured every half unit of time, after which the perturbed solution is brought back to its initial distance along the direction reached, and the exponent is the mean logarithmic growth rate of this distance. For the delay equation, the distance is the root mean square of the difference in $H$ over the last delay, and for the normal forms, it is the modulus of the difference in $z$.

For the snapshot attractors of Section~\ref{Sec_snap}, the $198\,000$ initial states are equally spaced in phase on the cycle of Eq.~\eqref{Eq_final}, and lifted to the space of histories for the delay equation. They all experience the same realization of the forcing up to $t=80$.

}

\bibliography{BF_DDE_refs}
\end{document}